\documentclass[aps,prb,twocolumn,floatfix]{revtex4-1}
\usepackage[english]{babel}
\usepackage[utf8]{inputenc}
\usepackage{amsmath}
\usepackage{amssymb}
\usepackage{caption}
\usepackage[caption=false]{subfig}
\usepackage{amssymb}
\usepackage{float}
\usepackage{epsfig}
\usepackage{placeins}
\usepackage{graphicx}
\usepackage{enumerate}
\usepackage{amsmath}
\usepackage{array,color}
\usepackage{natbib}
\usepackage{soul}
\usepackage{color, colortbl}
\usepackage[percent]{overpic}

\usepackage{natbib}
\usepackage[colorlinks=true,linkcolor=blue,citecolor=blue,urlcolor=blue]{hyperref}
\usepackage{tikz}
\usepackage{physics}

\begin{document}

\title{Néel and Mott transitions in the two-orbital Honeycomb Hubbard Model: role of Hund's coupling and next-nearest-neighbor hopping}
\author{Youssra Anene$^{1}$, Matteo Crispino$^{2,3}$, Luca de' Medici$^{4}$, Lorenzo Fratino$^{1,5}$}
\affiliation{
{$^1$ Laboratoire de Physique Th\'eorique et Mod\'elisation, CNRS UMR 8089, CY Cergy Paris Universit\'e, Cergy-Pontoise, France},\\
{$^2$ Institut für Theoretische Physik und Astrophysik and Würzburg-Dresden Cluster of Excellence ctd.qmat, Universität Würzburg, 97074 Würzburg, Germany},\\
{$^3$ Department of Physics and Astronomy, Alma Mater Studiorum, University of Bologna, 40127 Bologna, Italy}\\
{$^4$ LPEM, ESPCI Paris, PSL Research University, CNRS, Sorbonne Université, 75005 Paris France}\\
{$^5$ Univ. Lille, CNRS, Centrale Lille, Univ. Polytechnique Hauts-de-France, Junia-ISEN, UMR 8520 - IEMN, 59000 Lille, France}
}

\date{\today}

\begin{abstract}
We study the effect of Hund's coupling and next-nearest-neighbor hopping $t'$ on the competing Mott and antiferromagnetic phases in the half-filled two-orbital Hubbard model on the honeycomb lattice, using slave-spin mean-field theory. 
We construct the phase diagram for the critical interactions of the Mott and N\'eel transitions with respect to $t'$, a hopping that breaks particle-hole symmetry and frustrates N\'eel order in the strong-coupling regime. 
We observe that, below the Lifshitz transition at $t'/t=1/3$, the paramagnetic and antiferromagnetic solutions are insensitive to $t'$, while for $t'/t>1/3$ the critical interactions of both the Mott and the N\'eel transitions increase. Conversely, increasing the Hund's coupling decreases the critical interactions of both transitions, without changing the response of the Mott transition to $t'$. 
We also show that, in the absence of Hund's coupling, the semimetal-to-antiferromagnet transition is first order, realizing a coexistence region between a paramagnetic semimetal and an antiferromagnetic insulator; a finite Hund's coupling makes the transition continuous, and a large $t'$ makes it first order again.
 \end{abstract}

\maketitle

\section{Introduction}

The physics of strongly correlated electron systems arises from the competition between electronic kinetic energy and local Coulomb interactions. 
A central consequence of this competition is the Mott metal-insulator transition (MIT), in which electron-electron interactions drive the system into an insulating state at half filling~\cite{mottbook,auerbach2012interacting}. 
The Hubbard model provides a minimal framework for describing this correlation-driven localization and its interplay with magnetism~\cite{hubbard1963electron,gutzwiller1964effect,kanamori1963electron}.
 In multiorbital systems, an additional energy scale, Hund's exchange $J$, 
 favors high-spin local configurations and suppresses orbital fluctuations. At half filling, 
 it lowers the critical interaction for the Mott transition, can turn it first order,
 and promotes local-moment formation, making it a key ingredient for magnetism in transition-metal compounds~\cite{georges2013strong,de2017modeling,georges2024hund}.

The honeycomb lattice is a particularly clean setting in which to study these effects. 
Its noninteracting spectrum hosts Dirac points with a linearly vanishing density of states (DOS) at the Fermi level~\cite{wallace1947band}. 
Besides graphene, this electronic structure is realized in newly synthesized materials such as the layered Dirac semimetal BeN$_4$~\cite{bykov2021BeN4}. 
Since there is no nested Fermi surface, antiferromagnetism does not set in at infinitesimal coupling, as it does on the square lattice; a finite interaction is needed to stabilize N\'eel order, separating the semimetallic and antiferromagnetic phases~\cite{peres2004phase,kotov2012electron,sorella2012absence,assaad2013pinning,ostmeyer2021antiferromagnetic}.
Many honeycomb magnets are, however, multiorbital transition-metal compounds in which Hund's
coupling produces large local moments and further-neighbor couplings introduce magnetic frustration. 
Examples include the ilmenite manganates MgMnO$_3$ and ZnMnO$_3$, which realize $J_1$-$J_2$ honeycomb magnetism of Mn$^{4+}$ moments~\cite{MgMnO3_2019}, and the $S=3/2$ bilayer honeycomb compound Bi$_3$Mn$_4$O$_{12}$(NO$_3$), where frustrating interactions between the layers suppress long-range order~\cite{matsuda2019frustrated}. 
The closest realization of the half-filled two-orbital case is provided by $e_g^2$ Ni$^{2+}$ ($S=1$) honeycomb compounds.  BaNi$_2$V$_2$O$_8$ is a quasi-two-dimensional N\'eel antiferromagnet with dominant nearest-neighbor exchange and a weaker antiferromagnetic second-neighbor coupling~\cite{klyushina2017BaNi2V2O8}. In other Ni$^{2+}$ honeycomb magnets, such as NiPS$_3$, a dominant third-neighbor exchange instead stabilizes zigzag order~\cite{lancon2018NiPS3,scheie2023NiPS3}, even though their exchange couplings can be derived from a half-filled two-band Hubbard model~\cite{mellado2023NiPS3}.

In an itinerant description, the next-nearest-neighbor hopping $t'$ plays a dual role. It breaks particle-hole symmetry and reshapes the Dirac spectrum, and at strong coupling it generates a frustrating same-sublattice exchange with $J_2/J_1\simeq(t'/t)^2$. How Hund's coupling and $t'$ jointly control localization and N\'eel order, starting from a Dirac semimetal, has not been addressed systematically.

The aim of this work is to bridge this gap, by simulating the two-orbital Hubbard model on the half-filled honeycomb lattice within the slave-spin mean-field (SSMF) approach~\cite{de2005orbital,hassan2010slave,crispino2023slave}. The single-orbital model serves as a reference throughout and all the calculations are performed at zero temperature. Our findings indicate that: 
\begin{enumerate}[(i)]
    \item  for $t'/t<1/3$, 
the paramagnetic semimetal (PSM) SSMF solution is exactly independent of $t'$, because the $t'$ term shifts the Dirac point without changing the occupied states; 
    \item  beyond the Lifshitz point $t'/t=1/3$, the appearance of electron and hole pockets stabilizes the semimetal and raises both $U_{\mathrm{Mott}}$ and $U_{\mathrm{N\acute{e}el}}$; 
    \item  Hund's coupling strongly lowers $U_{\mathrm{N\acute{e}el}}$ compared with the SU(4)-symmetric case $J=0$, where the two-orbital model instead shows a first-order magnetic transition, with coexisting paramagnetic, weakly (AFI$_{\rm w}$), and strongly (AFI$_{\rm s}$) gapped AF solutions.
\end{enumerate}
The paper is organized as follows: Section~\ref{MM} introduces the model and the slave-spin method. 
Section~\ref{R} presents the results: the paramagnetic Mott transition in Sec.~\ref{R}A and N\'eel antiferromagnetism in Sec.~\ref{R}B, each discussed first for the square lattice, using known results as a reference, then for the honeycomb lattice at $t'=0$, and finally at finite $t'$.
Section~\ref{C} summarizes our conclusions, and the appendices contain technical details and benchmarks.


\section{Model and Method}\label{MM}
We consider a multiorbital repulsive Hubbard model with $M$ degenerate, nonhybridizing orbitals, with inter-orbital hopping neglected, such that
the hopping amplitudes are defined as:
\begin{equation}
t_{ij} =
\begin{cases}
t , & \text{if $i$ and $j$ are nearest neighbors}, \\
t', & \text{if $i$ and $j$ are next-nearest neighbors}.
\end{cases}
\end{equation}
The corresponding multiorbital Hubbard Hamiltonian reads:
\begin{align}\label{eq:hamiltonian}
H = - & \sum_{ij,m,\sigma} t_{ij}(\, d^{\dagger}_{im\sigma} d_{jm\sigma}+h.c.)
- \mu \sum_{i,m,\sigma} n_{im\sigma} \nonumber \\
& + U \sum_{i,m} n_{im\uparrow} n_{im\downarrow}
+ (U-2J) \sum_{i,m\neq m'} n_{im\uparrow} n_{im'\downarrow} \nonumber \\
& + (U - 3J) \sum_{i,m<m',\sigma} n_{im\sigma} n_{im'\sigma}.
\end{align}
Here, $d^{\dagger}_{im\sigma}$ ($d_{im\sigma}$) creates (annihilates) an electron at site $i$, in orbital $m$, with spin $\sigma$, and $n_{im\sigma}=d^{\dagger}_{im\sigma}d_{im\sigma}$. In the present work, we restrict our analysis to the two-orbital case ($m=1,2$). $\mu$ is the chemical potential.
The parameter $U$ denotes the intra-orbital Coulomb interaction, while $J$ is the density-density Hund’s coupling. 
At $J=0$, the interaction reduces to $\frac{U}{2}\sum_i n_i(n_i-1)$, with $n_i$ the total occupation of site $i$.
The model is then SU(4) symmetric in the four spin-orbital flavors, so that spin N\'eel order is degenerate with orbital and mixed spin-orbital N\'eel orders, and our $J=0$ results apply equally to them.
To investigate the Mott and magnetic transitions, we employ the SSMF approach~\cite{de2005orbital,de2017modeling,crispino2023slave}. 
This method enlarges the local Hilbert space by representing the physical electron operators in terms of auxiliary slave-spin variables and fermionic degrees of freedom, allowing local correlations and itinerant electronic dynamics to be treated through two coupled sectors. 
This formulation is particularly suitable for multiorbital systems~\cite{de2014selective,crispino2025paradigm,crispino2026local}, where the increasing size of the local Hilbert space makes the direct treatment of electronic correlations computationally demanding.

At the mean-field level, the slave-spin and fermionic degrees of freedom are decoupled, leading to two effective Hamiltonians: a slave-spin Hamiltonian that describes the local electronic correlations and a renormalized fermionic Hamiltonian that governs the quasiparticle dynamics.

The two Hamiltonians remain coupled through a set of mean-field parameters, which are determined self-consistently by iterating between the two sectors until convergence is achieved.

We formulate the SSMF equations for both paramagnetic (PM) and antiferromagnetic (AF) solutions and we apply them to the square and honeycomb lattice geometries. In the PM phase, spin symmetry is preserved, whereas in the AF phase, the lattice is divided into two inequivalent sublattices to account for the staggered magnetic order.
The resulting self-consistent solutions provide the quasiparticle weight and the magnetic order parameter.
A brief overview of the formalism is presented in Appendix~\ref{method}; more details can be found in Ref.~\onlinecite{crispino2023slave}.

\section{Results }\label{R}

\subsection{Paramagnetic phase}
In this section, we investigate the correlation-driven Mott MIT in the paramagnetic phase. We first recall the behavior of the square lattice, 
which has been studied extensively and serves as a reference.

\begin{figure}[ht]
\centering
\includegraphics[width=1\linewidth]{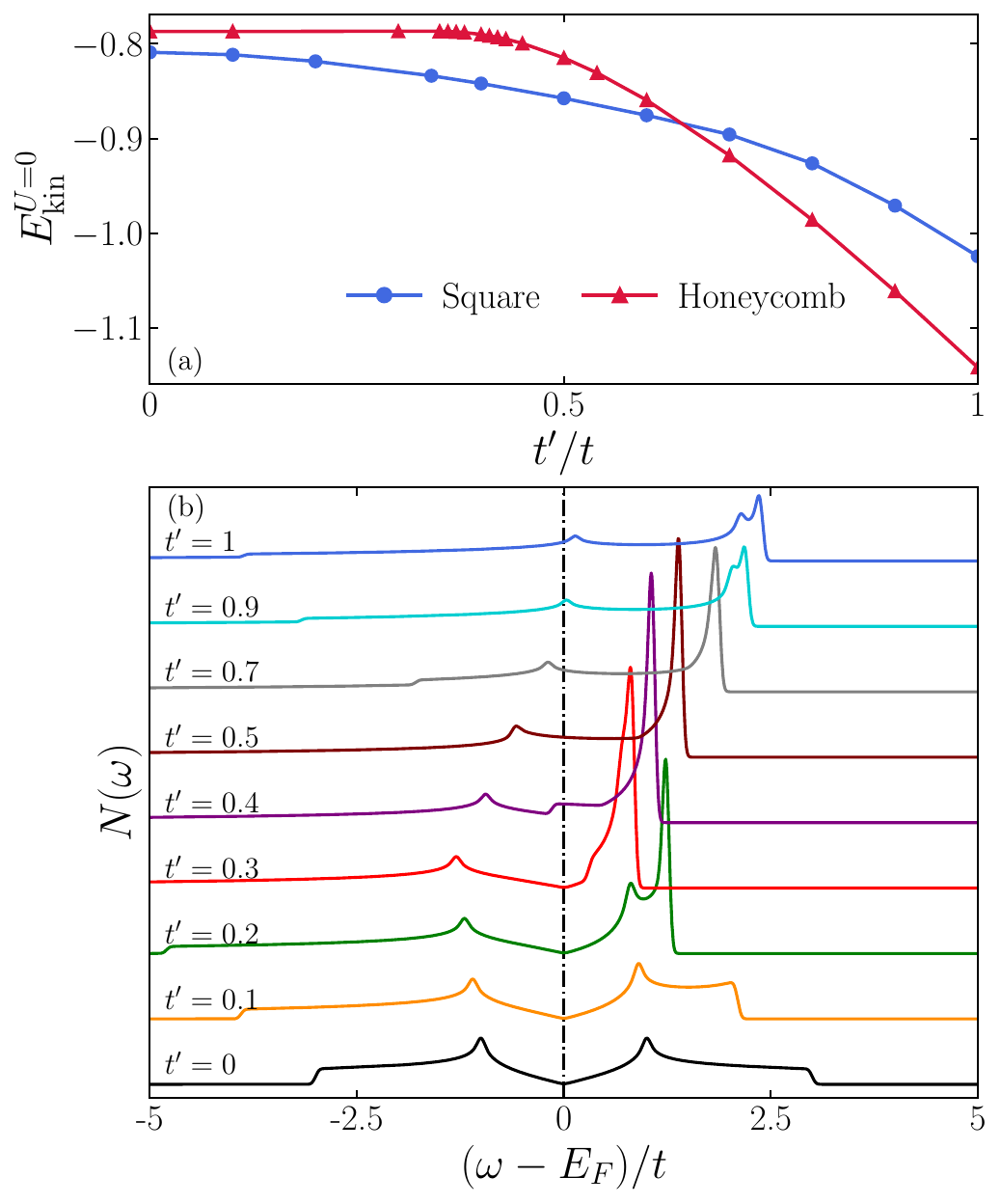}
\caption{ \raggedright
a) Kinetic energy per site and per spin as a function of the hopping ratio $t'/t$ in the noninteracting limit ($U=0$) for the tight-binding model on square (blue filled circles) and honeycomb (red filled triangles) lattices. 
b) Density of states (DOS) of the noninteracting tight-binding model on the honeycomb lattice at half filling for different values of $t'$.  
}\label{fig:E_kin_sq_hc}
\end{figure}

On the square lattice at half filling, the noninteracting system is metallic, with a perfectly nested Fermi surface and a van Hove singularity at the Fermi level. 
Within single-site approaches such as the Gutzwiller approximation and slave-boson or slave-spin mean-field theories, the single-orbital paramagnetic Mott transition occurs at the Brinkman-Rice value~\cite{brinkman1970application,kotliar1986new}
$U_{\mathrm{Mott}}=8|\bar{\varepsilon}|=128t/\pi^2\simeq13t$, where $\bar{\varepsilon}=2E^{U=0}_{\rm kin}$ is the noninteracting kinetic energy per site summed over spin, and $E^{U=0}_{\rm kin}$ is the kinetic energy per site and per spin shown in Fig.~\ref{fig:E_kin_sq_hc}a ($E^{U=0}_{\rm kin}=-8t/\pi^2\simeq-0.81t$ for the square lattice). 
A finite next-nearest-neighbor hopping $t'$ increases $U_{\mathrm{Mott}}$, as reported in slave-boson mean-field~\cite{Timirgazin_2016}, cellular dynamical mean-field theory (CDMFT)~\cite{fratino2017effects}, and coherent potential approximation (CPA)~\cite{le2012mott} studies. 
In this case, $t'$ modifies the Fermi-surface geometry and shifts the van Hove singularity, so the low-energy electronic structure, and with it the kinetic energy, changes already at weak $t'$. 
In multiorbital models, orbital degeneracy increases $U_{\mathrm{Mott}}$ at $J=0$, owing to the larger number of accessible local configurations~\cite{inaba2005finite,de2005orbital,de2017modeling}. A finite Hund's coupling instead suppresses orbital fluctuations, reduces $U_{\mathrm{Mott}}$, and turns the transition first order~\cite{georges2013strong,georges2024hund}. 
This has been established with a variety of many-body methods~\cite{de2017modeling,hallberg2015state,pruschke2005hund,PhysRevB.67.035119,B_nemann_1998,PhysRevB.57.12041,lu2008metal,takenaka2012variational,de2018metal,facio2017nature,chatzieleftheriou2023mott}.

We now turn to the honeycomb lattice. Its two-site basis gives rise to two energy bands associated with the inequivalent sublattices $A$ and $B$. Nearest-neighbor hopping connects opposite sublattices, whereas next-nearest-neighbor hopping connects sites belonging to the same sublattice. The band dispersions read
\begin{equation}
\varepsilon_{\pm}(\mathbf{k})=-t'g(\mathbf{k})\pm t|f(\mathbf{k})|,
\end{equation}
with
\begin{align}
f(\mathbf{k})&=1+e^{-i\mathbf{k}\cdot\mathbf{a}_1}+e^{-i\mathbf{k}\cdot\mathbf{a}_2},
\label{eq:fk}\\
g(\mathbf{k})&=2\cos(\mathbf{k}\cdot\mathbf{a}_1)+2\cos(\mathbf{k}\cdot\mathbf{a}_2)+2\cos[\mathbf{k}\cdot(\mathbf{a}_2-\mathbf{a}_1)],\label{eq:gk}
\end{align}
and primitive vectors $\mathbf{a}_{1,2}=a(\sqrt{3}/2,\pm1/2)$.

For $t'=0$, the total bandwidth is $W=6t$. At half filling, the two bands touch at the inequivalent Dirac points, where the density of states vanishes linearly with energy, so that the nearest-neighbor model realizes a semimetal. Throughout this work, we set $a=1$ and $t=1$.

\begin{figure}[ht]
\centering
\includegraphics[width=1\linewidth]{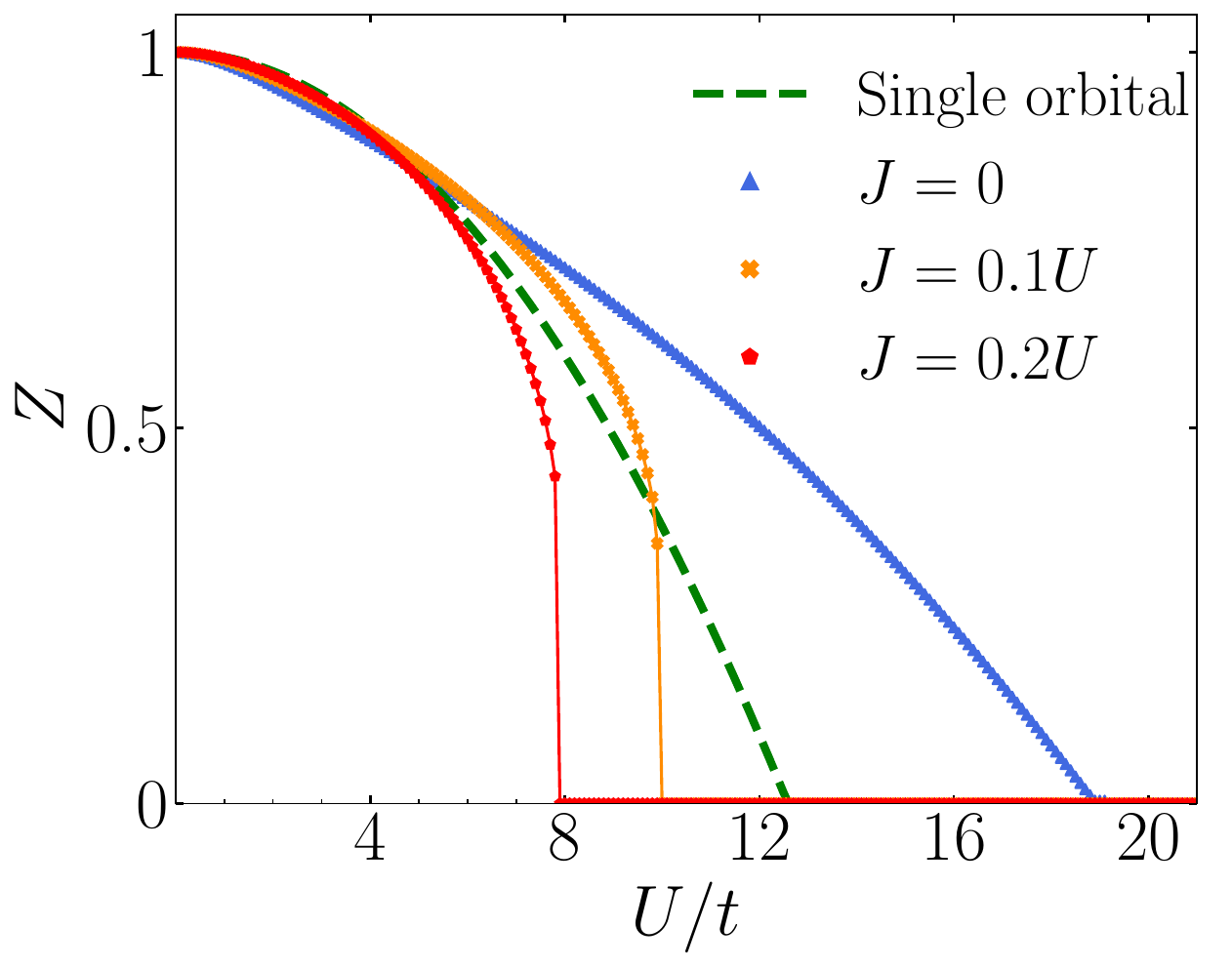}
\caption{
\raggedright
Quasiparticle weight $Z$ as a function of the normalized interaction strength $U/t$ on the honeycomb lattice. Results are shown for the single-orbital Hubbard model (green dashed line) and the two-orbital Hubbard model with Hund's coupling $J=0$ (blue filled triangles), $J=0.1U$ (orange filled crosses), and $J=0.2U$ (red filled pentagons). 
Increasing Hund's coupling enhances correlation effects, leading to stronger quasiparticle renormalization and a reduction of the critical interaction strength for the Mott transition. }
\label{fig:combined_Z}
\end{figure}

We first consider the Mott transition at $t'=0$. As shown in Fig.~\ref{fig:combined_Z}, the quasiparticle weight $Z$ decreases with increasing $U/t$. The qualitative picture is the same as on the square lattice.
 At $J=0$, the two-orbital model has a larger critical interaction than the single-orbital one, while finite Hund's coupling reduces $U_{\mathrm{Mott}}$ and changes the transition from continuous to first order. For the single-orbital model, we obtain $U_{\mathrm{Mott}}\simeq12.6t$, consistent with previous slave-boson~\cite{zhou2014doublon}, Gutzwiller~\cite{dahal2007importance}, DMFT~\cite{jafari2009dynamical}, and ED-DMFT~\cite{ebrahimkhas2011exact} results.

\begin{figure}[t]
\centering
\includegraphics[width=1\linewidth]{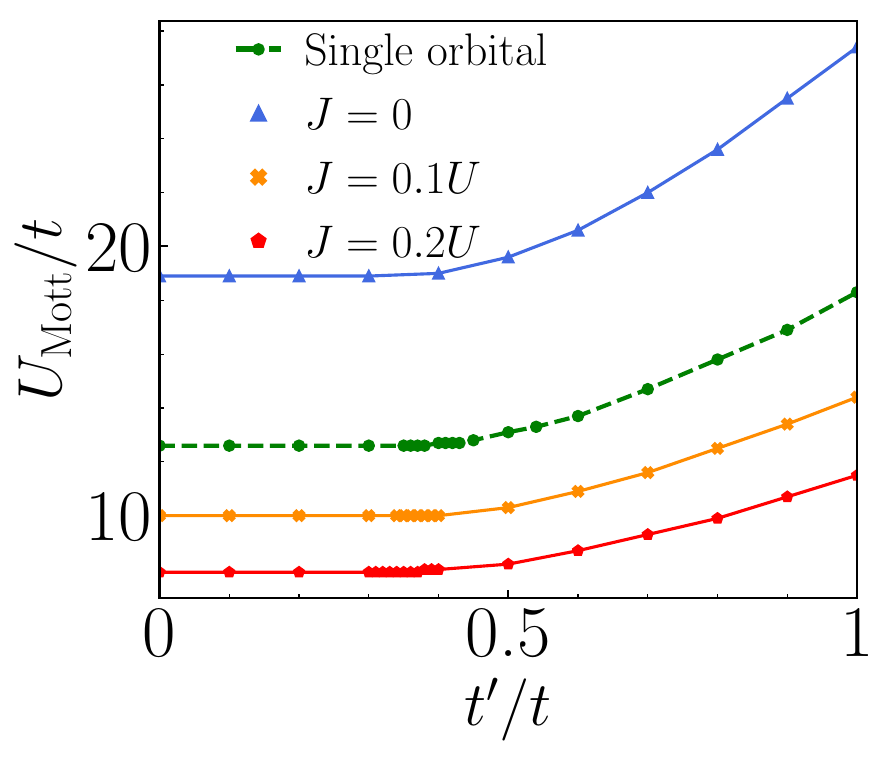}
\caption{
\raggedright
Critical interaction strength for the Mott transition, $U_{\mathrm{Mott}}/t$, as a function of the next-nearest-neighbor hopping $t'/t$ on the honeycomb lattice. 
Results are shown for the single-orbital Hubbard model (green dashed line with filled circles)
and the two-orbital Hubbard model with Hund's coupling $J=0$ (blue filled triangles), $J=0.1U$ (orange filled crosses), and $J=0.2U$ (red filled pentagons).  }
\label{fig:combined_U_mott}
\end{figure}

The comparison with the square lattice can be made quantitatively. Within single-site SSMF at half filling, a uniform quasiparticle weight rescales the entire dispersion, so that the occupied states, and hence the fermionic averages entering the slave-spin problem, are independent of $Z$ (see Eq.~\eqref{H_s} and Eq.~\eqref{H_f}). 
The paramagnetic solution therefore depends on the lattice only through $\bar{\varepsilon}$, and $U_{\mathrm{Mott}}\propto|\bar{\varepsilon}|$ for any number of orbitals and value of $J$, with a prefactor set by the local interaction. For a single orbital, this reduces to the Brinkman-Rice result. 
On the honeycomb lattice, $E^{U=0}_{\rm kin}\simeq-0.79t$, i.e., $|\bar{\varepsilon}|\simeq1.575t$, giving $U_{\mathrm{Mott}}\simeq12.6t$, slightly below the square-lattice value.
The lower critical interaction thus directly reflects the smaller kinetic energy of the honeycomb lattice, which is related to its reduced coordination number ($z=3$).
This relation also controls the response to $t'$. Figure~\ref{fig:E_kin_sq_hc}a shows the noninteracting kinetic energy per site and per spin, $E^{U=0}_{\mathrm{kin}}(t')$, for the half-filled honeycomb and square lattices, and Fig.~\ref{fig:combined_U_mott} shows the corresponding evolution of $U_{\mathrm{Mott}}$. 
On the honeycomb lattice, $t'$ enters the Hamiltonian as $-t'g(\mathbf{k})$ times the identity in sublattice space. It therefore shifts both bands without modifying the eigenstates, and moves the Dirac point to $E_{\mathrm{Dirac}}=3t'$.
For $t'/t<1/3$, the chemical potential follows this shift, the Fermi level remains pinned to the Dirac point (Fig.~\ref{fig:E_kin_sq_hc}b), and the lower band stays completely filled (see Fig.~\ref{fig:band_hc_tp}). Since $\sum_{\mathbf{k}}g(\mathbf{k})=0$ over the Brillouin zone, the kinetic energy is exactly independent of $t'$ in this regime, and so is $U_{\mathrm{Mott}}$. 
This explains the plateau in Fig.~\ref{fig:combined_U_mott}, in contrast with the square lattice, where $U_{\mathrm{Mott}}$ increases as soon as $t'$ is switched on.

A qualitative change occurs at $t'_c/t=1/3$. From Eq.~\eqref{eq:fk} and Eq.~\eqref{eq:gk} of $f$ and $g$, $|f(\mathbf{k})|^2=3+g(\mathbf{k})$, so the dispersion can be rewritten as $\varepsilon_{\pm}(\mathbf{k})=3t'\pm t|f(\mathbf{k})|-t'|f(\mathbf{k})|^2$.
For $t'>0$, the lower band therefore never rises above the Dirac energy, $\varepsilon_{-}(\mathbf{k})-3t'=-|f(\mathbf{k})|\,[t+t'|f(\mathbf{k})|]\leq0$, while the upper band, $\varepsilon_{+}(\mathbf{k})-3t'=|f(\mathbf{k})|\,[t-t'|f(\mathbf{k})|]$, drops below it wherever $|f(\mathbf{k})|>t/t'$. Since $|f(\mathbf{k})|\leq3$, with the maximum at $\Gamma$, this first happens at $t'/t=1/3$: the bottom of the upper band at the $\Gamma$ point reaches the Fermi level, and the point-like Fermi surface evolves into an electron pocket at $\Gamma$ and hole pockets at $K$ and $K'$ (see Appendix~\ref{af_frustration}).
The DOS at the Fermi level becomes finite, $|\bar{\varepsilon}|$ grows with $t'$, and $U_{\mathrm{Mott}}$ increases monotonically, as on the square lattice. 
The quasiparticle weight in Fig.~\ref{fig:Z_sq_hc_tp_para} shows the same behavior: the transition shifts to larger $U$ only beyond the plateau.

Overall, within single-site SSMF the effect of $t'$ on the paramagnetic Mott transition is entirely captured by the noninteracting kinetic energy. 
The number of orbitals and the Hund's coupling set the value of $U_{\mathrm{Mott}}$ and the order of the transition, but not its dependence on $t'$ (Fig.~\ref{fig:combined_U_mott}). 
In the paramagnetic phase, $t'$ therefore acts as a band-structure effect rather than as a frustration.

\subsection{Antiferromagnetic phase}

We now allow for spontaneous symmetry breaking and study the N\'eel antiferromagnetic (AF) phase, characterized by the staggered magnetization $m=\sum_\alpha|m_\alpha|$, where
\begin{equation}
m_\alpha=\langle n^{A}_{\alpha\uparrow}\rangle-\langle n^{A}_{\alpha\downarrow}\rangle
=\langle n^{B}_{\alpha\downarrow}\rangle-\langle n^{B}_{\alpha\uparrow}\rangle
\end{equation}
is the staggered moment of orbital $\alpha$, and $A$, $B$ denote the two sublattices. In the single-orbital model, and at finite $J$, where Hund's coupling favors parallel polarization of the orbitals ($m_1=m_2$), $m$ is the usual staggered spin magnetization $\sum_\alpha m_\alpha$; at $J=0$ the orbitals can also be polarized in opposite directions, as discussed below. As in the paramagnetic case, we first recall the behavior of the square lattice, then discuss the honeycomb lattice at $t'=0$, and finally consider finite $t'$.

On the square lattice at half filling and $t'=0$, the Fermi surface is perfectly nested, so an arbitrarily weak repulsion drives an AF instability that opens a gap at the Fermi level and stabilizes a N\'eel insulator~\cite{hirsch1985two,hirsch1989antiferromagnetism}. A finite $t'$ destroys perfect nesting, so that a finite interaction becomes necessary and $U_{\mathrm{N\acute{e}el}}$ increases with $t'$. 
This has been found with slave-boson~\cite{Timirgazin_2016,Yu_2010,yang2000impact,li2012magnetic}, Hartree-Fock~\cite{PhysRevB.35.3359,Hofstetter_1998}, CDMFT~\cite{fratino2017effects}, and variational-cluster~\cite{yamada2013magnetic} approaches. For sufficiently large $t'$, the transition becomes first order~\cite{li2012magnetic}. In multiorbital models, Hund's coupling favors high-spin local configurations, suppresses local fluctuations, and stabilizes AF order, as shown for the square lattice~\cite{PhysRevB.56.1196} and for the Bethe lattice within the same SSMF formalism used here~\cite{crispino2023slave}.

The honeycomb lattice, although also bipartite, has no Fermi surface at half filling. Its Dirac spectrum, with a vanishing DOS at the Fermi level, removes the weak-coupling instability, and a finite interaction is required to establish long-range AF order~\cite{peres2004phase,kotov2012electron}. For the single-orbital model, we obtain $U_{\mathrm{N\acute{e}el}}\simeq3.1t$, which lies about 20\% below quantum Monte Carlo estimates (see Appendix~\ref{AF_benchmark}), improving the Hartree-Fock result~\cite{feldner2010magnetism} of $U_{\mathrm{N\acute{e}el}}=2.23t$. Within the mean-field description, a uniform N\'eel order acts on each spin species as a staggered sublattice potential, i.e., as a Dirac mass, so any finite $m$ opens a gap at the $K$ points (Appendix~\ref{AF_benchmark}).

\begin{figure*}[htbp]
\centering
\begin{minipage}[t]{0.63\textwidth}
\centering
\begin{overpic}[width=\linewidth]{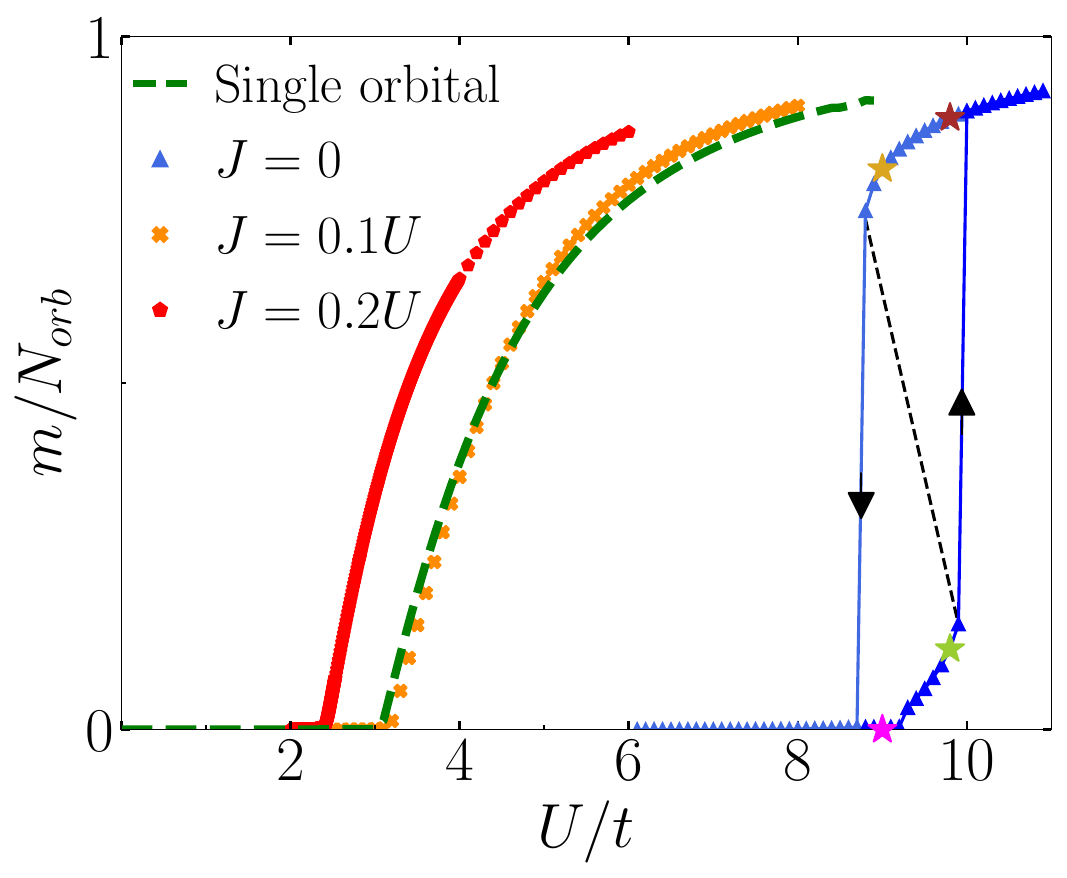}
  \put(2,81){\large a)}
\end{overpic}
\end{minipage}
\hfill
\begin{minipage}[t]{0.35\textwidth}
\centering
\begin{overpic}[width=\linewidth]{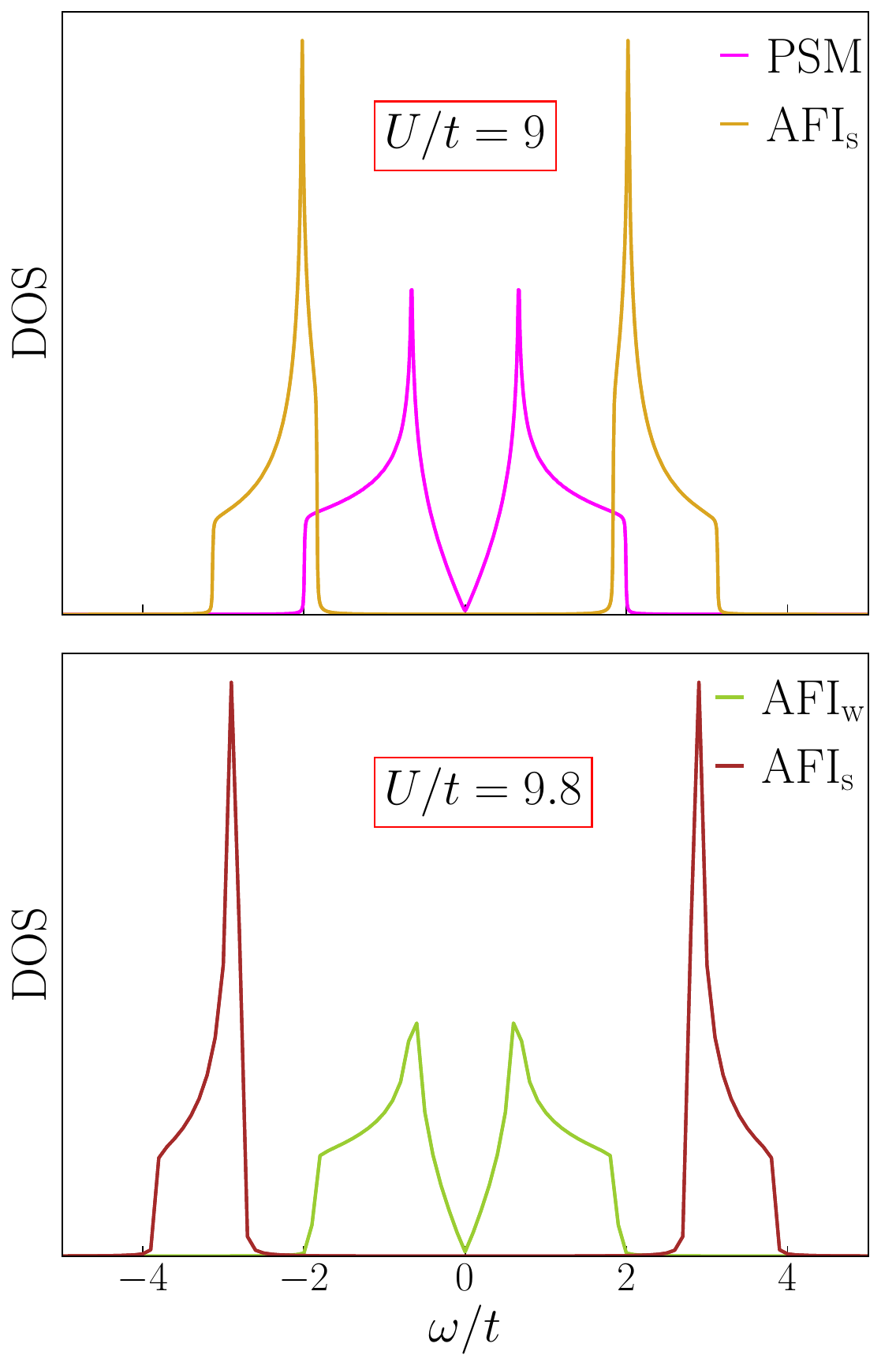}
  \put(4,100){\large b)}
\end{overpic}
\end{minipage}
\caption{
\raggedright
(a) Staggered magnetization per orbital $m/N_{orb}$ as a function of the normalized interaction strength $U/t$ on the honeycomb lattice.
Results are shown for the single-orbital Hubbard model (dashed green line) and the two-orbital Hubbard model with Hund's coupling \(J=0\) (blue filled triangles), $J=0.1U$ (orange filled crosses), and $J=0.2U$ (red filled pentagons). 
At $J=0$, a hysteresis region is observed, giving rise to two distinct solution branches: the light-blue filled triangles correspond to calculations initialized from the large $U$ insulating state with decreasing $U$, whereas the dark-blue filled triangles correspond to calculations initialized from the weak-coupling semimetallic state with increasing $U$.
The coexistence of these branches is indicative of a first-order magnetic transition. On the $J=0$ decreasing-$U$ branch the two orbitals are polarized in opposite directions, $m_1=-m_2$, a spin-orbital N\'eel order equivalent to spin N\'eel order by the SU(4) symmetry of the $J=0$ model (Appendix~\ref{no_orb_sel}). Arrows mark the jumps at $U^{\mathrm{N\acute{e}el}}_{1}$ and $U^{\mathrm{N\acute{e}el}}_{3}$, and the dashed line is a guide to the eye for the unstable solution connecting the two branches.
(b) The DOS for the self-consistent solutions marked by the colored stars in (a).  The top panel, at $U=9t$, shows the paramagnetic semimetal (PSM) and the strongly magnetized AF insulator (AFI$_{\rm s}$). The bottom panel, at $U=9.8t$, shows the weakly and strongly magnetized AF insulating phases, AFI$_{\rm w}$ and AFI$_{\rm s}$, respectively; the small AFI$_{\rm w}$ gap is not resolved on this scale (see text).}
\label{fig:combined_mag_all}
\end{figure*}

Figure~\ref{fig:combined_mag_all}a shows the staggered magnetization for the single- and two-orbital models. As on the square and Bethe lattices~\cite{crispino2023slave}, Hund's coupling strongly favors AF order. $U_{\mathrm{N\acute{e}el}}$ decreases from $\simeq9t$ at $J=0$ to $\simeq2.5t$ at $J=0.2U$,
below the single-orbital value. 
The two-orbital model at $J=0$ exhibits a markedly different behavior. Within SSMF, $U_{\mathrm{N\acute{e}el}}$ is approximately three times larger than in the single-orbital case, and the transition is first order, with a pronounced hysteresis. This behavior is consistent with the SU(4) symmetry of the J=0 model (Sec.~\ref{MM}), for which the local interaction does not favor spin moments over orbital or spin-orbital ones. A finite Hund's coupling breaks this symmetry, favors high-spin configurations, and restores a continuous transition at much lower interaction strength.For this SU(4) case, quantum Monte Carlo finds the Mott insulator to be a columnar valence-bond solid rather than a N\'eel state~\cite{Zhou2016}, which our two-sublattice ansatz cannot describe; our $J=0$ results should therefore be read as properties of the N\'eel channel within mean-field theory. In all solutions the two orbitals carry staggered moments of equal magnitude, $|m_1|=|m_2|$ (Appendix~\ref{no_orb_sel}).

To characterize the coexistence region at $J=0$, we perform the self-consistent calculations along two paths. 
Starting from the AF insulator at large $U$ and decreasing the interaction, the strongly magnetized solution persists down to $U^{\mathrm{N\acute{e}el}}_{1}$, below which it collapses onto the paramagnetic semimetal (light-blue branch in Fig.~\ref{fig:combined_mag_all}a).
 Starting instead from the paramagnetic semimetal at weak coupling and increasing $U$, the solution remains nonmagnetic up to $U^{\mathrm{N\acute{e}el}}_{2}$, where the paramagnetic state becomes unstable and a weakly magnetized solution develops continuously. 
This solution exists up to $U^{\mathrm{N\acute{e}el}}_{3}$, where the magnetization jumps onto the strongly magnetized branch (dark-blue branch). We obtain $U^{\mathrm{N\acute{e}el}}_{1}\simeq8.8t$, $U^{\mathrm{N\acute{e}el}}_{2}\simeq9.3t$, and $U^{\mathrm{N\acute{e}el}}_{3}\simeq10t$.

\begin{figure}[htbp]
\centering
\includegraphics[width=1\linewidth]{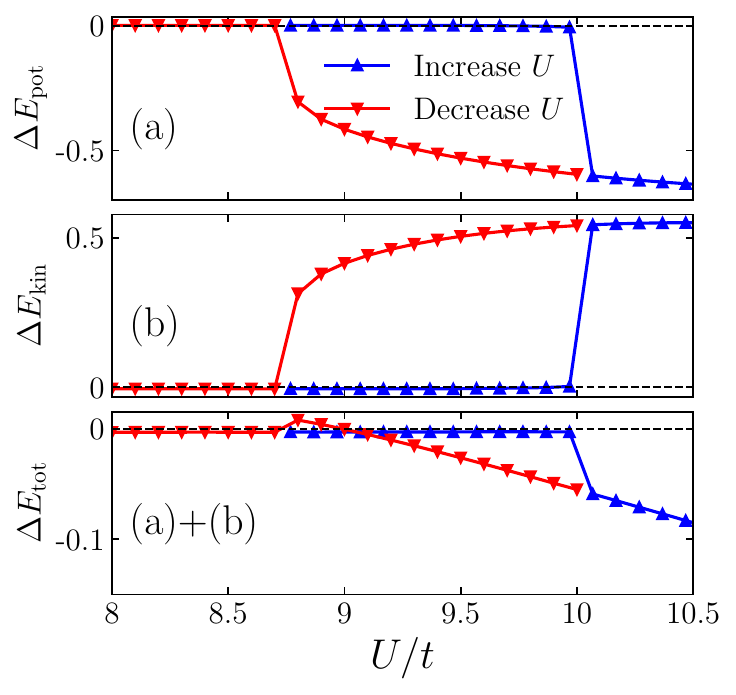}
\caption{\raggedright
Energy differences between the antiferromagnetic and paramagnetic solutions on the honeycomb lattice as a function of $U/t$ for $J=0$ and $t'=0$: (a) potential energy difference, $\Delta E_{\rm pot}$; (b) kinetic energy difference, $\Delta E_{\rm kin}$; and (a)+(b) total energy difference, $\Delta E_{\rm tot}=\Delta E_{\rm kin}+\Delta E_{\rm pot}$. Blue upward triangles and red downward triangles denote the increasing-$U$ and decreasing-$U$ branches, respectively. The horizontal dashed line indicates zero energy difference. 
The increasing-$U$ branch is paramagnetic below $U^{\mathrm{N\acute{e}el}}_{2}$, follows the weakly magnetized solution for $U^{\mathrm{N\acute{e}el}}_{2}<U<U^{\mathrm{N\acute{e}el}}_{3}$, and joins the strongly magnetized one above $U^{\mathrm{N\acute{e}el}}_{3}$; the decreasing-$U$ branch follows the strongly magnetized solution down to $U^{\mathrm{N\acute{e}el}}_{1}$.}
\label{fig:energy_differences}
\end{figure}

Figure~\ref{fig:combined_mag_all}b shows the DOS of the competing solutions. For $U^{\mathrm{N\acute{e}el}}_{1}<U<U^{\mathrm{N\acute{e}el}}_{2}$ (e.g., $U=9t$), the PSM coexists with the AFI$_{\rm s}$, in which both orbitals carry staggered moments of equal magnitude. 
For $U^{\mathrm{N\acute{e}el}}_{2}<U<U^{\mathrm{N\acute{e}el}}_{3}$ (e.g., $U=9.8t$), two AF insulating solutions coexist. We characterize them by comparing their kinetic and potential energies with those of the paramagnetic solution at the same $U$ (Fig.~\ref{fig:energy_differences}), defining $\Delta E_{\rm kin,pot}=E^{\rm AF}_{\rm kin,pot}-E^{\rm para}_{\rm kin,pot}$. 
The AFI$_{\rm w}$ solution, obtained on increasing $U$, stays close to the paramagnet: $\Delta E_{\rm kin}\simeq\Delta E_{\rm pot}\simeq0$, its quasiparticle weight remains relatively large, $Z\simeq0.63=Z^{\rm para}$, and its gap, $\Delta\simeq0.3t$, is the Dirac mass opened by the small staggered magnetization, compared with $\Delta\simeq10t$ for the AFI$_{\rm s}$.
A Dirac mass empties only the window $|\omega|<\Delta/2$, where the semimetallic DOS is already small, and leaves the DOS elsewhere essentially unchanged, so this gap is not visible on the scale of Fig.~\ref{fig:combined_mag_all}b.
The AFI$_{\rm s}$ solution, obtained on decreasing $U$, has $\Delta E_{\rm pot}\simeq-0.6t$ and $\Delta E_{\rm kin}\simeq+0.53t$ at $U=9.8t$, and thus a lower total energy than the paramagnetic solution, $\Delta E_{\rm tot}<0$. Neither solution shows the kinetic-energy gain that characterizes superexchange-driven (Heisenberg-type) antiferromagnetism in Refs.~\onlinecite{PhysRevB.95.235109,taranto2012signature,crispino2026local}: the weakly magnetized solution barely differs from the paramagnet, and the strongly magnetized one lowers the potential energy at the expense of kinetic energy, the signature of potential-energy-driven (Slater-like) antiferromagnetism. 
Since the strongly magnetized solution has the lower total energy wherever the two AF solutions coexist (bottom panel of Fig.~\ref{fig:energy_differences}), the weakly magnetized one is metastable.

\begin{figure}[htbp]
\centering
\includegraphics[width=1\linewidth]{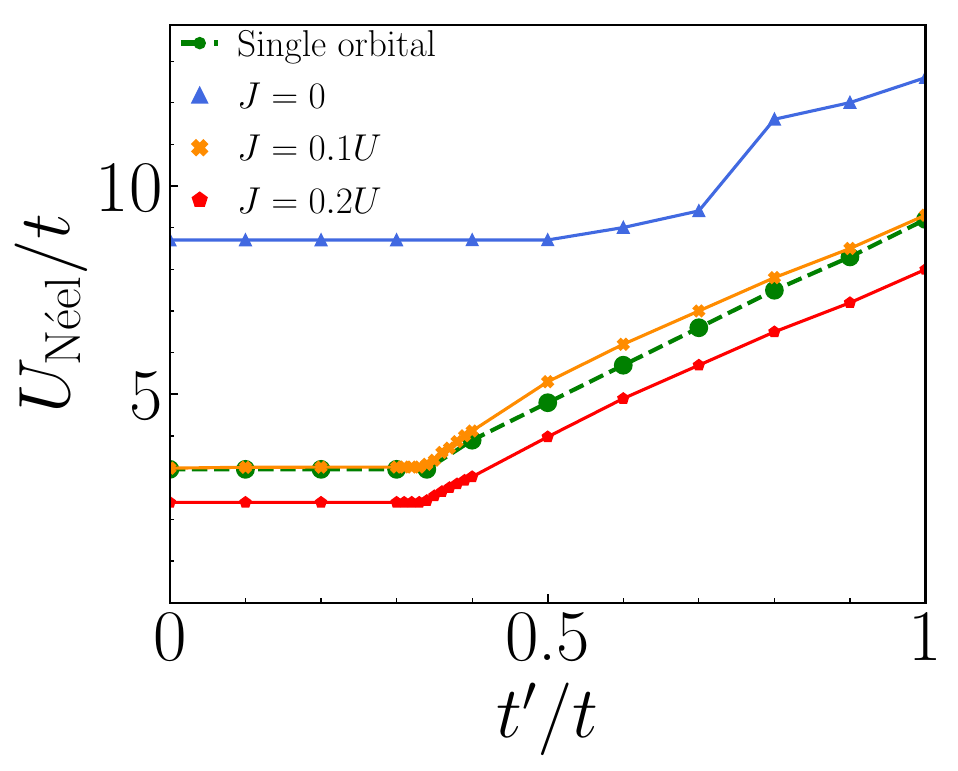}
\caption{ \raggedright
Critical interaction strength for the magnetic transition, $U_{\text{Néel}}/t$, as a function of the next-nearest-neighbor hopping parameter $t'/t$ on the honeycomb lattice. 
Results are shown for the single-orbital Hubbard model (green dashed line with filled circles) and the two-orbital Hubbard model with Hund's coupling $J=0$ (blue filled triangles), $J=0.1U$ (orange filled crosses), and $J=0.2U$ (red filled pentagons). For $J=0$, where the transition is first order, the plotted value is the lower stability limit $U^{\mathrm{N\acute{e}el}}_{1}$ of the AF insulator (see text); for the other curves, it is the interaction below which the staggered magnetization vanishes. All values are obtained by decreasing $U$ from the AF insulator.}\label{fig:phase_U_neel}
\end{figure}

The thresholds $U^{\mathrm{N\acute{e}el}}_{1,2,3}$ are stability limits of the individual solutions. The thermodynamic transition follows from the total energies: $\Delta E_{\rm tot}$ changes sign at $U_c\simeq9.0t$, between $U^{\mathrm{N\acute{e}el}}_{1}$ and $U^{\mathrm{N\acute{e}el}}_{2}$, where the paramagnetic semimetal gives way directly to the strongly magnetized AF insulator.
In Fig.~\ref{fig:phase_U_neel} we report, for $J=0$, the lower stability limit $U^{\mathrm{N\acute{e}el}}_{1}$, obtained by decreasing $U$ from the AF insulator, which provides a lower bound for the onset of N\'eel order.

We finally consider finite $t'$, whose effect on the noninteracting electronic structure was discussed in Sec.~\ref{R}A. For $t'/t<1/3$, the lower band remains completely filled and $t'$ shifts both bands rigidly.
The bare staggered susceptibility involves only interband processes, whose energy denominators $2t|f(\mathbf{k})|$ are independent of $t'$, and the paramagnetic slave-spin solution is itself $t'$-independent. 
The onset of N\'eel order is therefore, within our numerical accuracy, independent of $t'$ in this regime, which explains the plateau of $U_{\mathrm{N\acute{e}el}}$ in Fig.~\ref{fig:phase_U_neel} for the single-orbital model and for finite $J$.
It is the magnetic counterpart of the plateau found for $U_{\mathrm{Mott}}$.

Above the Lifshitz point~\cite{lifshitz1960anomalies}, $t'_c/t=1/3$, the point-like Fermi surface turns into electron and hole pockets (Appendix~\ref{af_frustration}), and $U_{\mathrm{N\acute{e}el}}$ increases for the single-orbital model and for finite $J$.
Within our two-sublattice ansatz, this is a band-structure effect. Inside the pockets both bands are either occupied or empty, so interband staggered processes are prevented by the Pauli principle there and the staggered susceptibility decreases.
Equivalently, the paramagnet gains kinetic energy from the pockets, whereas a gapped N\'eel state, whose bands do not overlap, gains essentially none. 
The frustrating exchange $J_2/J_1\simeq(t'/t)^2$ expected at strong coupling would act for any $t'>0$; the plateau below $t'_c$ shows that it does not control $U_{\mathrm{N\acute{e}el}}$ within the present single-site treatment.
For $J=0.1U$, the critical interactions of the single- and two-orbital models become comparable.
For $J=0.2U$, $U_{\mathrm{N\acute{e}el}}$ remains below the single-orbital value over the whole range studied. For $J=0$, the lower stability limit $U^{\mathrm{N\acute{e}el}}_{1}$ remains nearly constant up to $t'/t\simeq0.5$ and increases only beyond. 
Since it belongs to the strongly magnetized solution, whose large gap keeps its bands from overlapping up to larger $t'$, it is insensitive to the small pockets that appear just above the Lifshitz point.

The hopping $t'$ can also change the order of the magnetic transition at $J\neq0$: for $J=0.1U$, on decreasing $U$ the staggered magnetization drops discontinuously to zero for $t'/t\gtrsim0.5$ (Appendix~\ref{finite_tp_mag}).
At $J=0$, the transition remains first order for all values of $t'$ considered. 
A frustration-induced shift and change in the order of the magnetic transition have also been reported for the single-orbital Hubbard model on frustrated Bethe lattices within DMFT~\cite{peters2009half,eckstein2007phase,zitzler2004phase}.
Overall, within our approach $t'$ affects N\'eel order only above the Lifshitz point, through the reconstructed Fermi surface, while Hund's coupling lowers $U_{\mathrm{N\acute{e}el}}$ at all $t'$ relative to the $J=0$ case.

\section{Conclusion}\label{C}

In this work, we have investigated the interplay between electronic correlations, lattice geometry, magnetic ordering, and orbital degrees of freedom in Hubbard models on the honeycomb lattice using the slave-spin mean-field approach, with the square lattice as a reference.

In the paramagnetic sector, Hund's coupling reduces $U_{\mathrm{Mott}}$ and turns the continuous transition found at $J=0$ into a first-order one, consistent with previous multiorbital studies. The hopping $t'$ changes the critical interaction but not the nature of the transition. For $t'/t<1/3$, the Fermi level remains pinned to the Dirac point and the occupied states are unchanged, so that, within single-site SSMF, $U_{\mathrm{Mott}}$ is exactly independent of $t'$.
Beyond the Lifshitz point, electron and hole pockets develop and $U_{\mathrm{Mott}}$ increases monotonically. In this sector, $t'$ therefore acts through the band structure rather than as a frustration. Within the considered parameter space, the N\'eel state is always preferred over the underlying paramagnetic Mott transition. 

In the magnetic sector, Hund's coupling plays the dominant role. By enhancing local moments, it lowers $U_{\mathrm{N\acute{e}el}}$ far below its value in the orbitally degenerate $J=0$ model, to about 20\% below the single-orbital value at $J=0.2U$, and renders the transition continuous at $t'=0$. At $J=0$, where the interaction is SU(4) symmetric, the N\'eel solution instead appears through a first-order transition from the paramagnetic semimetal to a strongly magnetized AF insulator at $U_c\approx9.0t$, with a metastable weakly magnetized solution in the coexistence region. This behavior, absent in the single-orbital model and at the Hartree level, is suppressed by a finite Hund's coupling.
Above the Lifshitz point, $U_{\mathrm{N\acute{e}el}}$ increases (for $J=0$ only beyond $t'/t\simeq0.5$). Within our two-sublattice ansatz this is a band-structure effect: the gapped N\'eel state is nearly insensitive to $t'$ as long as its bands do not overlap, whereas the paramagnet gains kinetic energy from the electron and hole pockets. At $J=0$ the magnetic transition remains first order for all $t'$ considered, whereas at $J=0.1U$ it becomes first order again for $t'/t\gtrsim0.5$.

The closest realizations of the half-filled two-orbital case are $e_g^2$ Ni$^{2+}$ honeycomb compounds: N\'eel-ordered members with weak $J_2$, such as BaNi$_2$V$_2$O$_8$~\cite{klyushina2017BaNi2V2O8}, are consistent with the N\'eel order we find at large $U$ and small $t'$, while Mn$^{4+}$ systems such as MgMnO$_3$ and ZnMnO$_3$~\cite{MgMnO3_2019} involve three $t_{2g}$ orbitals and are relevant only qualitatively.
Four limitations should be kept in mind. First, the Hund's term is treated in its density-density form, which overestimates the tendency to magnetic order compared with the rotationally invariant Kanamori interaction~\cite{antipov2012role} and may also favor first-order transitions. Second, the single-site, two-sublattice ansatz cannot describe non-N\'eel states. In localized $J_1$-$J_2$ honeycomb models, N\'eel order gives way classically to spiral order for $J_2/J_1>1/6$ (Ref.~\onlinecite{Fouet2001}), i.e., for $t'/t\gtrsim0.4$, and, for $S=1/2$, to valence-bond phases beyond $J_2/J_1\simeq0.22$ (Ref.~\onlinecite{Ganesh2013}); zigzag order, as in NiPS$_3$, additionally requires a third-neighbor exchange~\cite{scheie2023NiPS3}.
Third, real materials often involve frustration beyond in-plane hopping, as in the interlayer couplings of Bi$_3$Mn$_4$O$_{12}$(NO$_3$)~\cite{matsuda2019frustrated}.
Fourth, single-site mean-field theory neglects transverse spin fluctuations and nonlocal correlations: it overestimates the ordered moment compared with quantum Monte Carlo (Appendix~\ref{AF_benchmark}) and cannot describe the columnar valence-bond order found by quantum Monte Carlo at the SU(4) point~\cite{Zhou2016}. Cluster extensions of the slave-spin method~\cite{PhysRevB.104.094524} and unrestricted magnetic ans\"atze would address the second and fourth limitations.
Within these limits, our results show that in a multiorbital Dirac semimetal, Hund's coupling lowers both critical interactions, $t'$ acts through the Lifshitz reconstruction of the Fermi surface rather than through frustration, and their interplay decides whether the semimetal-N\'eel transition is continuous or first order, providing a mean-field reference for cluster and quantum Monte Carlo studies of multiorbital honeycomb magnets.


\begin{acknowledgments}
We acknowledge helpful discussions with Andreas Honecker, Maria Chatzieleftheriou, Guy Trambly de Laissardière and Evgeny Stepanov. M.C. acknowledges financial support by the Deutsche Forschungsgemeinschaft (DFG, German Research Foundation) under Germany’s Excellence Strategy through the Würzburg-Dresden Cluster of Excellence on Complexity, Topology and Dynamics in Quantum Matter ctd.qmat (EXC 2147, Project-id No. 390858490), by the DFG-funded SFB 1170 ToCoTronics (Project No. 258499086), and by the MUR funding within the FIS2 (No. 1236, 01-08-2023) Project No. FIS-2023-00144 (CUP J53C25001880001).
The authors used Claude Opus 5.5 (Anthropic) and GPT-6.2 Sol to assist with revising the manuscript text.
\end{acknowledgments}


\appendix

\section*{Appendix}
\section{Slave-spin technique}\label{method}
The $Z_2$ slave-spin formalism~\cite{de2005orbital,de2017modeling} maps the interacting fermionic problem onto an enlarged Hilbert space containing auxiliary fermions and slave-spin degrees of freedom. The physical fermion operators are represented as
\begin{equation}
d_{im\sigma}=f_{im\sigma}O_{im\sigma},
\qquad
d^\dagger_{im\sigma}=O^\dagger_{im\sigma}f^\dagger_{im\sigma},
\end{equation}
where $f_{im\sigma}$ are auxiliary fermions and $O_{im\sigma}=S^-_{im\sigma}+c_{im\sigma}S^+_{im\sigma}$ acts on the slave-spin sector, where the gauge parameter $c_{im\sigma}$ is chosen according to the local fermionic occupancy~\cite{de2005orbital,de2017modeling}. The physical Hilbert space is recovered by imposing the local constraint
\begin{equation}
n^f_{im\sigma}=f^\dagger_{im\sigma}f_{im\sigma}=
S^z_{im\sigma}+\frac{1}{2}
\end{equation}
with the constraint enforced by Lagrange multipliers.

At the mean-field level, the slave-spin and fermionic sectors are decoupled, yielding an effective interacting slave-spin Ising-like Hamiltonian $H_s$ and a renormalized free-fermion Hamiltonian $H_f$. They read:
\begin{equation}
  H_s=\sum_{im\sigma} (h_{im\sigma}O_{im\sigma}^\dagger+\text{H.c.})+\sum_{im\sigma}\lambda_{im\sigma}S_{im\sigma}^z+H_{\text{int}}[S^z],
  \label{H_s}
\end{equation}
where,
\begin{equation}
    h_{im\sigma}=-\sum_j t_{ij}\langle O_{jm\sigma}\rangle_s \langle f_{im\sigma}^\dagger f_{jm\sigma}\rangle _f
\end{equation}
and 
\begin{equation}
\begin{aligned}
H_f &= \sum_{km\sigma}
\sqrt{Z_{m\sigma}^A Z_{m\sigma}^B}\,
\left(
\epsilon_k f_{kAm\sigma}^\dagger f_{kBm\sigma}
+\text{H.c.}
\right)\\
&\quad - \sum_{km\sigma,\nu=A,B}
\left(
\mu+\tilde{\lambda}_{m\sigma}^\nu
-Z_{m\sigma}^\nu\gamma_k
\right)
f_{k\nu m\sigma}^\dagger f_{k\nu m\sigma}.
\end{aligned}
\label{H_f}
\end{equation}
The two sectors remain coupled through self-consistent mean-field parameters and the local constraints. The quasiparticle weight is determined from the slave-spin expectation value as
\begin{equation}
Z_{im\sigma}=|\langle O_{im\sigma}\rangle_s|^2
\end{equation}
The coupled slave-spin and fermionic problems are solved self-consistently at zero temperature.

To describe antiferromagnetic order, we introduce two inequivalent sublattices, $A$ and $B$, and allow the slave-spin expectation values and Lagrange multipliers to differ between them. In the reduced Brillouin zone, the resulting fermionic Hamiltonian can be written in terms of the sublattice-dependent quasiparticle weights $Z^\nu_{m\sigma}$ and effective Lagrange multipliers $\tilde{\lambda}^{\nu}_{m\sigma}$, with $\nu=A,B$. Diagonalization yields two quasiparticle branches,
\begin{align}\nonumber
&\Lambda_{\mathbf{k}}^{\pm} =
\frac{-(\tilde{\lambda}^A+\tilde{\lambda}^B)
+(Z^A+Z^B)\gamma_{\mathbf{k}}}{2} \notag\\ \nonumber
&\pm\frac{1}{2}
\left\{
\left[(\tilde{\lambda}^A-\tilde{\lambda}^B)-(Z^A-Z^B)\gamma_{\mathbf{k}}\right]^2
+4Z^AZ^B|\epsilon_{\mathbf{k}}|^2
\right\}^{1/2}
\end{align}
where the orbital and spin indices have been omitted for compactness, and $\epsilon_{\mathbf{k}}$ and $\gamma_{\mathbf{k}}$ are the intersublattice (nearest-neighbor) and intrasublattice (next-nearest-neighbor) parts of the noninteracting dispersion; on the honeycomb lattice, $|\epsilon_{\mathbf{k}}|=t|f(\mathbf{k})|$ and $\gamma_{\mathbf{k}}=-t'g(\mathbf{k})$. In the N\'eel state, the quasiparticle weights of a given spin generally differ on the two sublattices, so $t'$ also enters the antiferromagnetic bands through the term proportional to $(Z^A-Z^B)\gamma_{\mathbf{k}}$. At $t'=0$, the antiferromagnetic gap at the $K$ points is
\begin{equation}
\Delta=|\tilde{\lambda}^A-\tilde{\lambda}^B|.
\end{equation}
In the paramagnetic limit, $Z^A=Z^B$ and $\tilde{\lambda}^A=\tilde{\lambda}^B$, leading to gap closure. The density of states shown in Fig.~\ref{fig:dos_band_hc} is calculated from the quasiparticle bands $\Lambda_{\mathbf{k}}^{\pm}$, with a Lorentzian broadening $\eta=0.01t$; it does not include incoherent (Hubbard-band) spectral weight, which single-site SSMF does not describe~\cite{de2017modeling,crispino2026tunable}.

For a detailed mathematical derivation, we refer the reader to Ref.~\onlinecite{crispino2023slave}.

\section{Paramagnetic Phase: Dependence of the Mott Transition on $t'$}\label{tp_sq_hc}
\begin{figure}[ht]
    \centering

    \begin{minipage}{0.9\linewidth}
        \centering
        \begin{overpic}[width=\linewidth]
            {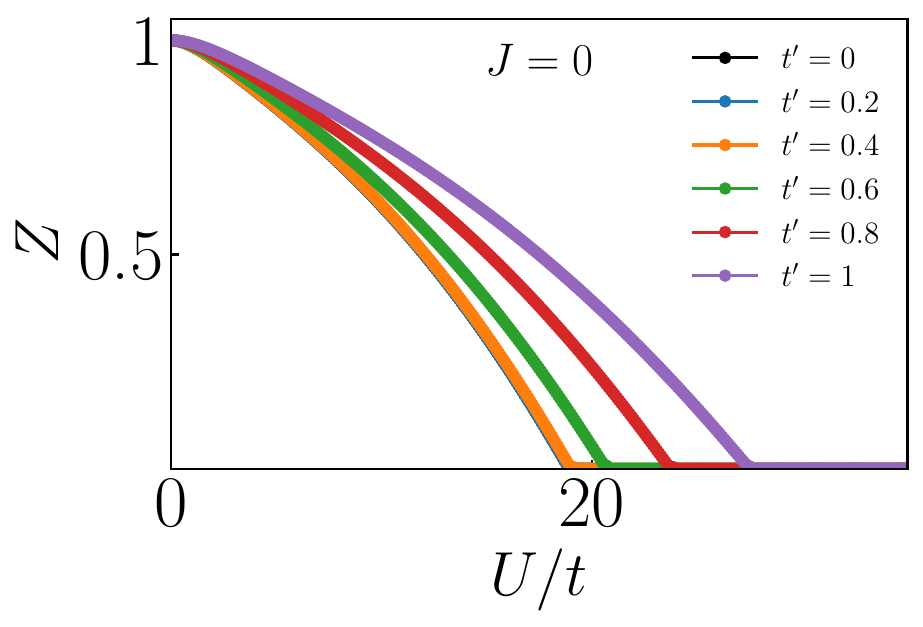}
            \put(2,65){\large (a)}
        \end{overpic}
    \end{minipage}

    \vspace{0.3cm}

    \begin{minipage}{0.9\linewidth}
        \centering
        \begin{overpic}[width=\linewidth]
            {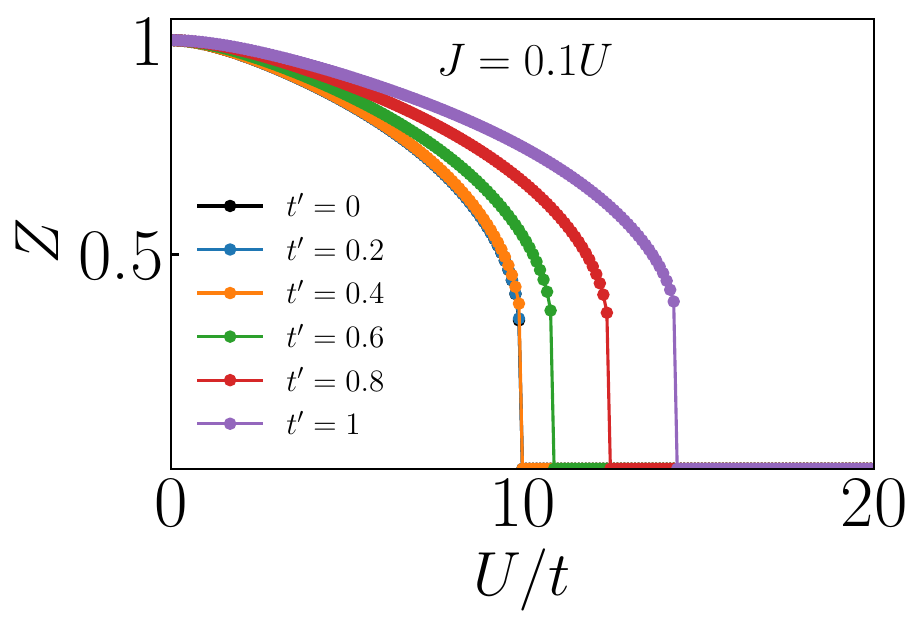}
            \put(2,75){\large (b)}
        \end{overpic}
    \end{minipage}

    \caption{\raggedright
    Dependence of the quasiparticle weight $Z$ on the interaction
    strength $U/t$ for different values of $t'$ on the honeycomb lattice:
    a) $J=0$ and b) $J=0.1U$.
    }
    \label{fig:Z_sq_hc_tp_para}
\end{figure}

Figure~\ref{fig:Z_sq_hc_tp_para} shows the evolution of the quasiparticle weight, $Z$, as a function of the interaction strength, $U$, for different values of the next-nearest-neighbor hopping parameter, $t'$. Results are presented both in the absence of Hund's coupling ($J=0$) and for a finite Hund's coupling ($J=0.1U$).

\section{Benchmark: AF in single orbital case}\label{AF_benchmark}
\begin{figure*}[htbp]
\centering
\begin{minipage}[t]{0.49\textwidth}
\centering
\begin{overpic}[width=\linewidth]{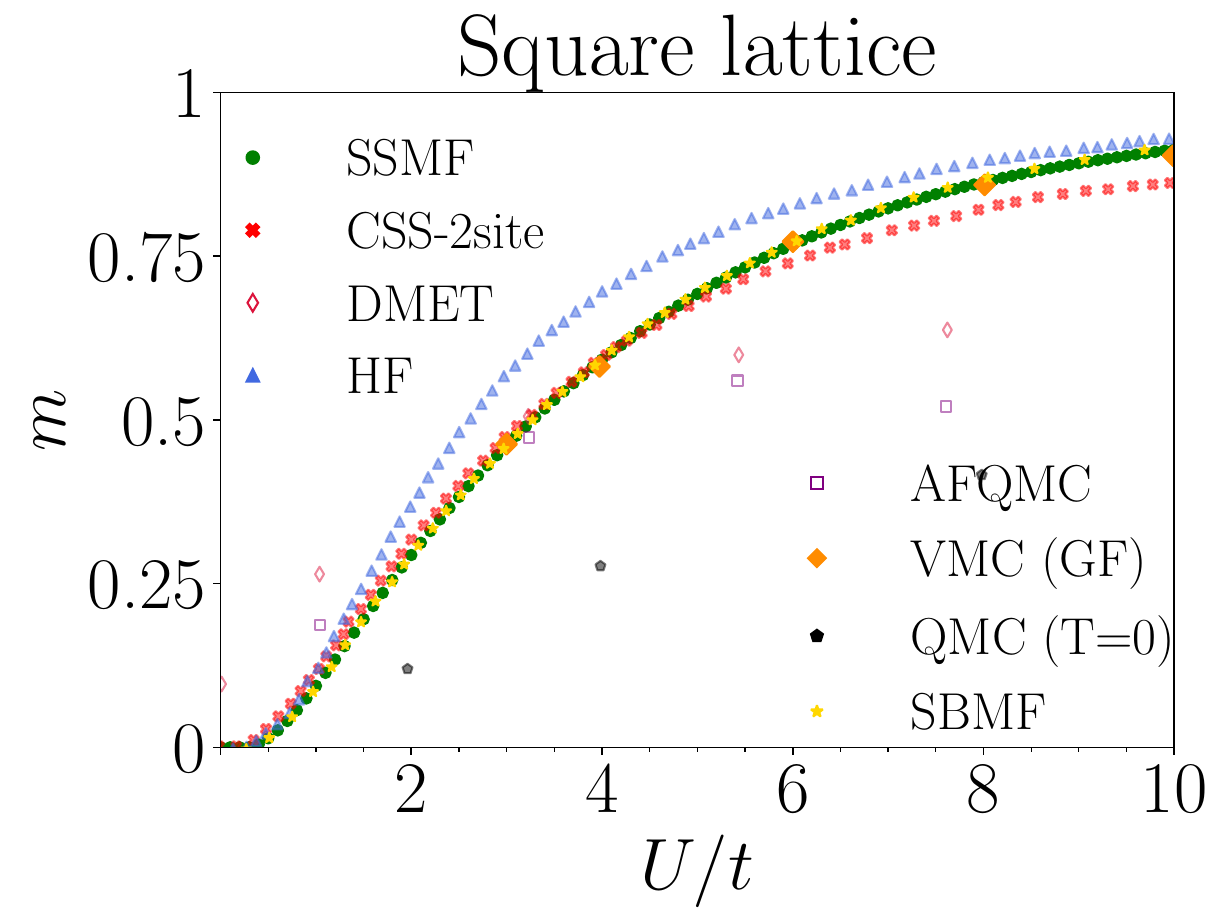}
  \put(2,81){\large a)}
\end{overpic}
\end{minipage}
\hfill
\begin{minipage}[t]{0.49\textwidth}
\centering
\begin{overpic}[width=\linewidth]{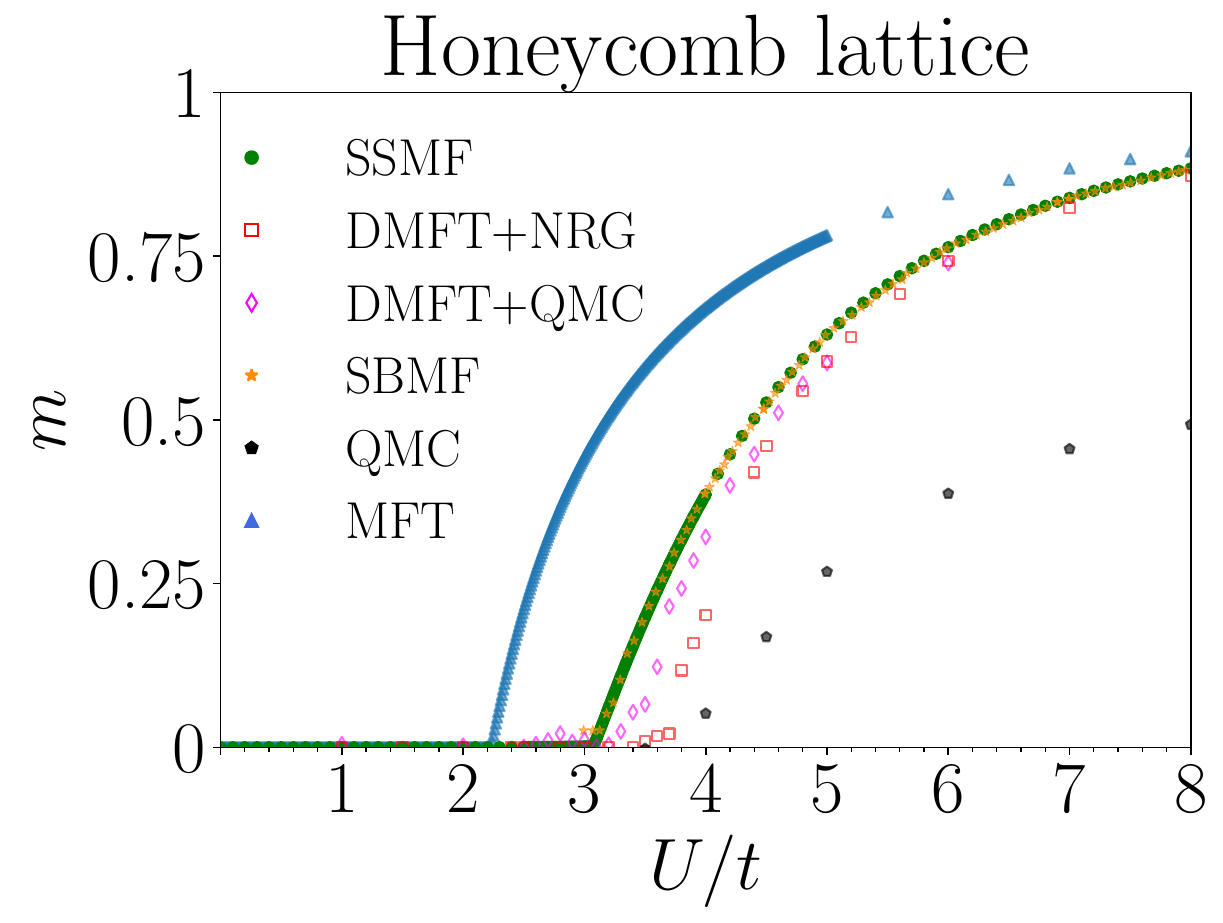}
  \put(2,81){\large b)}
\end{overpic}
\end{minipage}
\caption{
\raggedright
(a) Staggered magnetization $m$ as a function of the interaction strength $U/t$ on the square lattice, computed using several theoretical approaches. Slave-spin mean-field (SSMF) results are shown as green filled circles, while two-site cluster slave-spin (CSS-2site) data are shown as red crosses \cite{PhysRevB.104.094524}. Hartree-Fock (HF) predictions are represented by blue triangles \cite{hirsch1989antiferromagnetism, hirsch1985two}. Auxiliary-field quantum Monte Carlo (AFQMC) and density matrix embedding theory (DMET) results are shown as open purple squares and open crimson diamonds, respectively \cite{zheng2016ground}. Additional quantum Monte Carlo (QMC) data are plotted as black pentagons \cite{hirsch1985two, hirsch1983monte, yokoyama1987variational}. Variational Monte Carlo with a Gutzwiller wave function (VMC-GF) results are shown as filled orange diamonds \cite{yokoyama1987variational}. Slave-boson mean-field (SBMF) results are shown as yellow stars~\cite{fresard1995metal}.
(b) Variation of staggered magnetization $m$ with $U/t$ on the honeycomb lattice. Mean-field theory (MFT~\cite{feldner2010magnetism}) outcomes are depicted by blue triangles, and slave-spin mean-field (SSMF) results by green circles. Slave-boson mean-field (SBMF~\cite{fresard1995metal}) calculations are shown as orange stars. Reference data from dynamical mean-field theory combined with quantum Monte Carlo (DMFT+QMC~\cite{gull2011continuous,werner2006continuous}) and numerical renormalization group (DMFT+NRG~\cite{RevModPhys.47.773,RevModPhys.80.395}) solvers are represented by open magenta diamonds and open red squares, respectively. Quantum Monte Carlo (QMC~\cite{assaad2013pinning,sorella2012absence}) results appear as black pentagons. All reference data in (b) are adapted from Ref.~\onlinecite{PhysRevB.101.125103}, where the staggered magnetization is normalized to a maximum of 1/2; we rescaled them by a factor of 2 to match our normalization, $m=|\langle n_\uparrow\rangle-\langle n_\downarrow\rangle|$.}
\label{fig:combined_mag}
\end{figure*}

For the square lattice, Fig.~\ref{fig:combined_mag}a compares the staggered magnetization obtained within the single-site SSMF approach, which is in good agreement with the result obtained within the variational Monte Carlo with a Gutzwiller wave function (VMC-GF)~\cite{yokoyama1987variational},
to results from two-site cluster slave-spin calculations (CSS-2site)~\cite{PhysRevB.104.094524}, Hartree-Fock (HF) theory~\cite{hirsch1989antiferromagnetism,hirsch1985two}, slave-boson mean-field theory (SBMF)~\cite{fresard1995metal}, Quantum Monte Carlo (QMC)~\cite{hirsch1985two, hirsch1983monte, yokoyama1987variational}, density matrix embedding theory (DMET)~\cite{zheng2016ground}, 
and auxiliary-field quantum Monte Carlo (AFQMC)~\cite{zheng2016ground} extrapolated to the thermodynamic limit. At strong coupling, the single-site SSMF slightly overestimates the magnetization relative to the cluster result, reflecting the neglect of short-range intersite correlations in the single-site approximation. The cluster calculation partially restores quantum fluctuations, leading to a reduction of the ordered moment.

Despite this limitation, the single-site slave-spin method captures the correct qualitative behavior of the staggered magnetization, reproducing its monotonic increase with $U/t$ and saturation at strong coupling, while significantly improving upon HF theory by incorporating correlation effects. DMET closely follows the AFQMC benchmark for $U/t \gtrsim 3$, while showing larger deviations at weaker coupling due to finite cluster-size effects. AFQMC provides a numerically exact reference, confirming the overall trends obtained within both single-site and cluster slave-spin approaches. Quantitatively, however, single-site SSMF overestimates the ordered moment at intermediate and strong coupling on both lattices, as expected for a method that neglects transverse spin fluctuations.

\begin{figure}[htbp]
\centering
\includegraphics[width=1\linewidth]{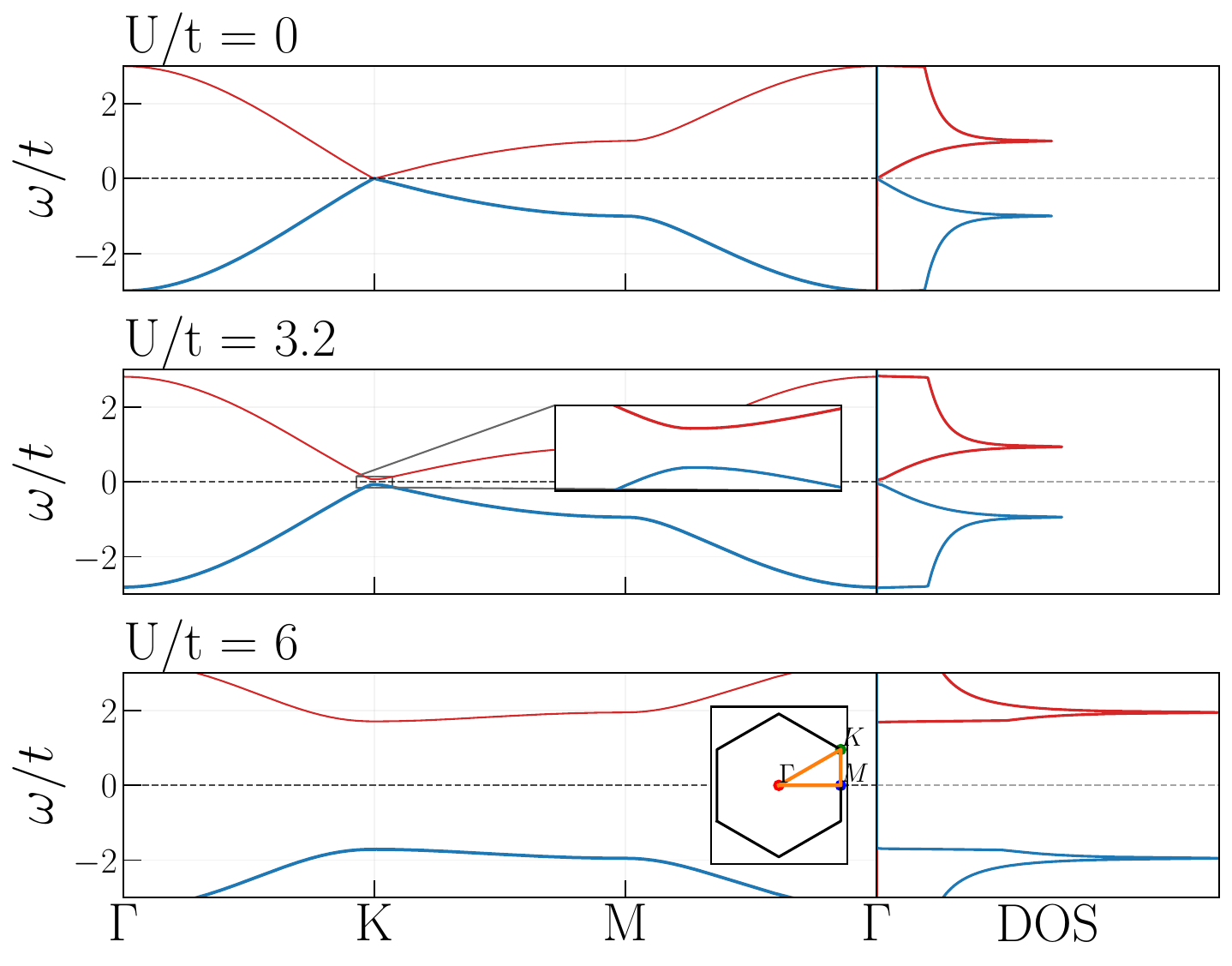}
\caption{\raggedright 
    Band structure (left) and local density of states (right) of the single-orbital model on the honeycomb lattice at $t'=0$, for $U/t = 0$, $3.2$, and $6$.}
    \label{fig:dos_band_hc}
\end{figure}

For the honeycomb lattice, the staggered magnetization shown in Fig.~\ref{fig:combined_mag}b is compared with results from Kotliar-Ruckenstein slave-boson mean-field theory~\cite{fresard1995metal} and other established methods. The slave-spin and slave-boson results are found to be nearly indistinguishable and closely follow the trends obtained from DMFT combined with numerical renormalization group (NRG~\cite{RevModPhys.47.773,RevModPhys.80.395}) and quantum Monte Carlo (QMC~\cite{gull2011continuous,werner2006continuous}) impurity solvers. Both approaches predict the onset of antiferromagnetism at $U/t \approx 3.1$. Beyond this critical value (e.g., at $U/t=3.2$), a gap opens in both the band structure and the density of states, as shown in Fig.~\ref{fig:dos_band_hc}.

This represents a significant improvement over the simple mean-field prediction, $U/t\approx2.23$ (Ref.~\onlinecite{feldner2010magnetism}).
The critical interaction we obtain lies about 20\% below lattice quantum Monte Carlo estimates: $U_c/t=3.869\pm0.013$ (Ref.~\onlinecite{sorella2012absence}), $U_c/t\simeq3.78$ (Ref.~\onlinecite{assaad2013pinning}), and $U_c/t=3.835(14)$ from hybrid Monte Carlo (Ref.~\onlinecite{ostmeyer2021antiferromagnetic}).
\section{No orbital selectivity in the absence of Hund's coupling $J$} \label{no_orb_sel}
\begin{figure}[htbp]
\centering
\includegraphics[width=0.7\linewidth]{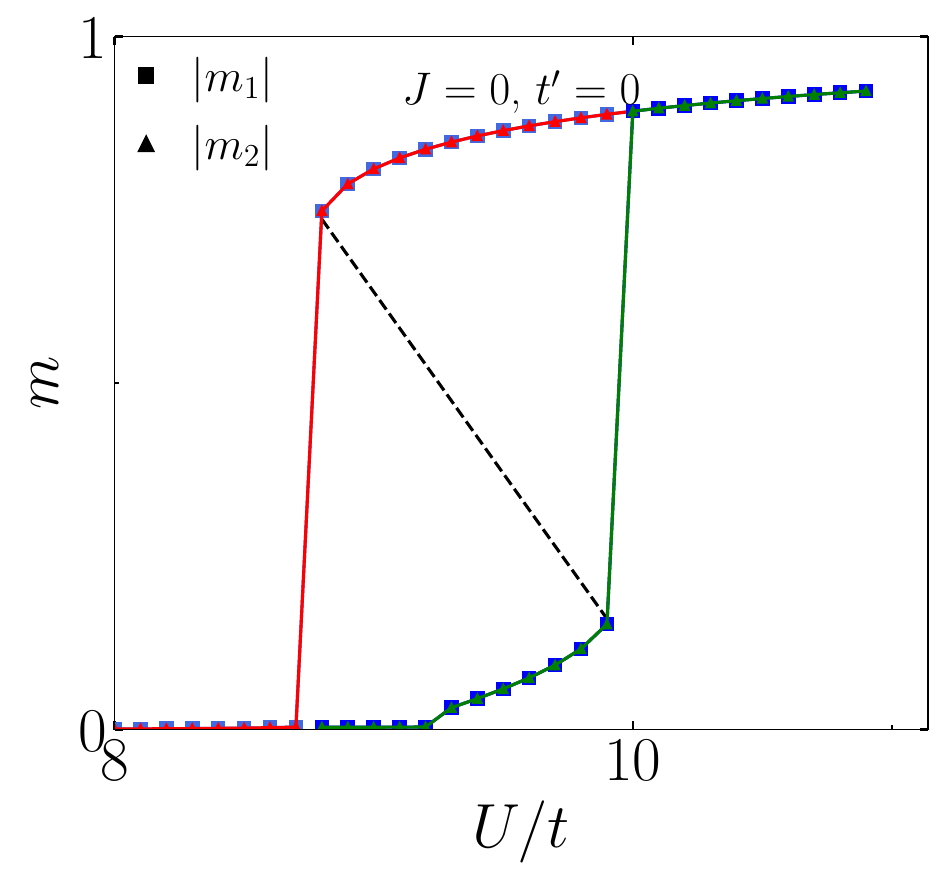}
\caption{ \raggedright The $U/t$ dependence of the magnitudes of the orbital staggered magnetizations, $|m_1|$ and $|m_2|$, on the honeycomb lattice for $J=0$ and $t'=0$, on both branches of the coexistence region, showing that the two orbitals carry equal staggered moments and, therefore, exhibit no orbital selectivity. The dashed line is a guide to the eye for the unstable solution connecting the two branches.}\label{fig:m1_m2_neel}
\end{figure}

Figure~\ref{fig:m1_m2_neel} shows the staggered magnetizations of the two orbitals at $J=0$ and $t'=0$ on both branches of the coexistence region. They have equal magnitudes, $|m_1|=|m_2|$, indicating the absence of orbital selectivity. At $J=0$, the relative sign of the two magnetizations does not distinguish physically different states, since reversing the spin of one orbital maps one configuration onto the other while leaving the Hamiltonian invariant (Sec.~\ref{MM}). The two configurations are therefore symmetry-related and have identical energies, quasiparticle weights, gaps, and total magnetization $m=|m_1|+|m_2|$. The relative sign obtained in a self-consistent calculation depends on the initial conditions rather than on the branch of the coexistence region. A finite $J$ breaks this symmetry and favors spin N\'eel order, since a same-spin pair of electrons in different orbitals costs $U-3J$, compared with $U-2J$ for an opposite-spin pair. Accordingly, our solutions at $J=0.1U$ exhibit $m_1=m_2$.
\section{Effect of $t'$ on the staggered magnetization}\label{finite_tp_mag}
\begin{figure}[htbp]
    \centering

    \begin{overpic}[width=0.9\columnwidth]
        {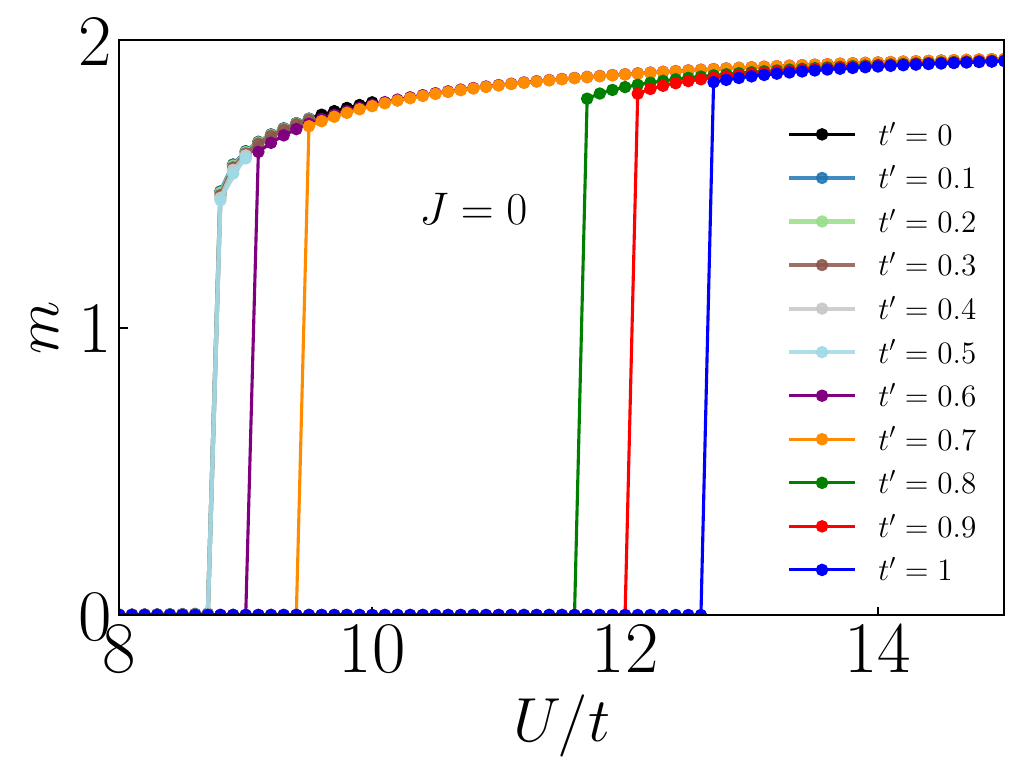}
        \put(2,77){\large a)}
    \end{overpic}

    \vspace{0.2cm}

    \begin{overpic}[width=0.9\columnwidth]
        {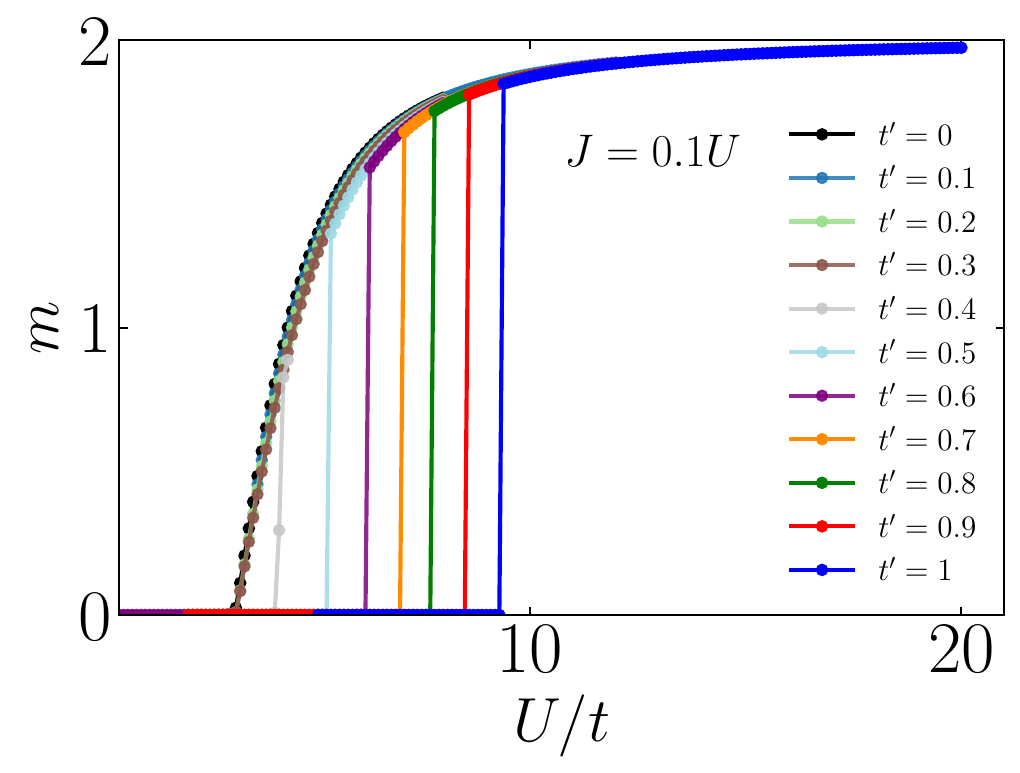}
        \put(2,77){\large b)}
    \end{overpic}

    \caption{\raggedright
    Dependence of the staggered moment summed over the two orbitals, $|m_1|+|m_2|$, on the interaction strength $U/t$ for different values of $t'$ on the honeycomb lattice, for a) $J=0$ and b) $J=0.1U$. All curves are obtained starting from large $U$ and decreasing $U$.
    }
    \label{fig:m_sq_hc_tp_af}
\end{figure}

Figure~\ref{fig:m_sq_hc_tp_af}a shows that, for $J=0$, the staggered magnetization curves for different values of $t'$ overlap when $t'<0.5$. For larger values of $t'$, the critical interaction strength at which the staggered magnetization becomes finite, signaling the onset of magnetic order, shifts to higher values as $t'$ increases. In contrast, for finite Hund's coupling ($J=0.1U$, Fig.~\ref{fig:m_sq_hc_tp_af}b), the staggered magnetization curves overlap for $t'<0.4$, and the magnetic transition remains continuous. At $t'=0.4$, however, the onset of a change in the nature of the transition becomes apparent. For sufficiently large $t'$ ($t'>0.4$), the staggered magnetization exhibits a clear discontinuous jump, indicating a first-order magnetic transition. At $t'=0.7$, an additional calculation on increasing $U$ confirms the hysteresis: the AF solution survives down to $U\simeq7.1t$ on decreasing $U$, while the paramagnet persists up to $U\simeq9.1t$ on increasing $U$.
\section{Band structure and Fermi surface for finite $t'$}\label{af_frustration}
\begin{figure}[htbp]
\centering
\includegraphics[width=1\linewidth]{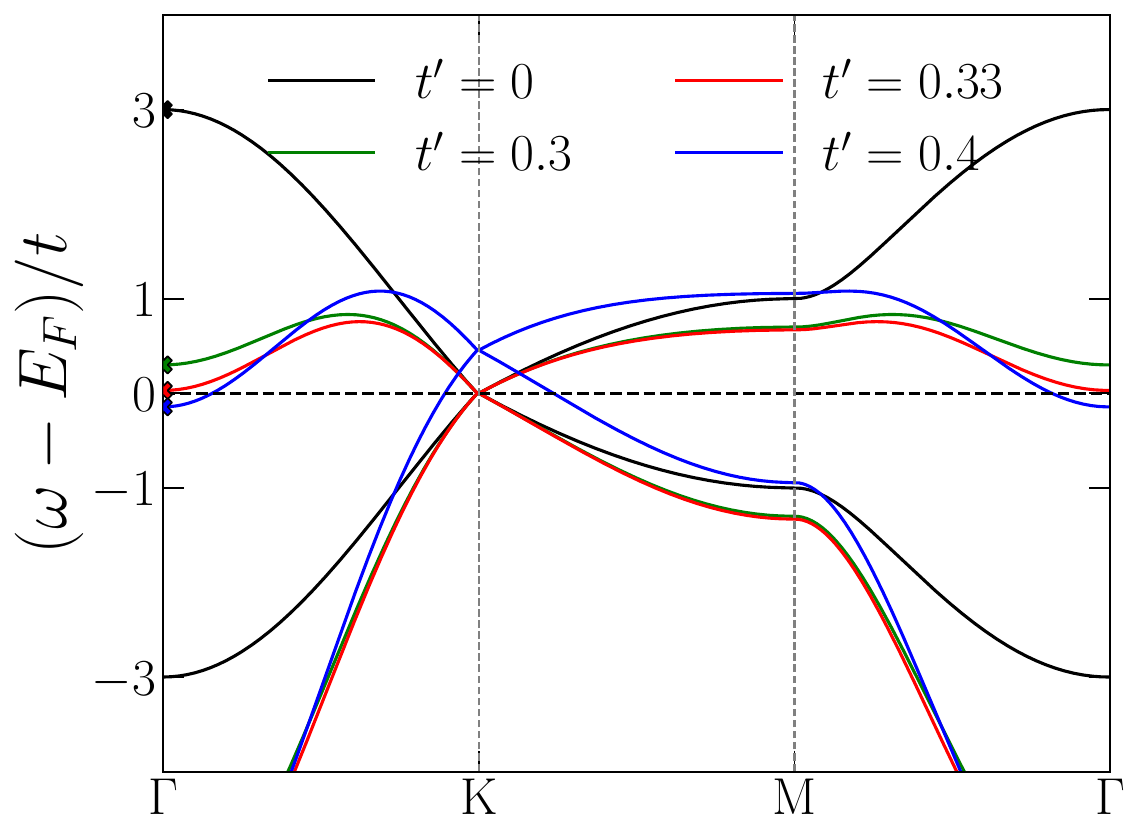}
    \caption{\raggedright
    Noninteracting band structure of the honeycomb lattice along the high-symmetry path of the Brillouin zone for $t'=0$, $0.3$, $0.33$, and $0.4$. Crossed markers indicate the band edge at the $\Gamma$ point.
    }    \label{fig:band_hc_tp}
\end{figure}

\begin{figure}[htbp]
\centering
\includegraphics[width=1\linewidth]{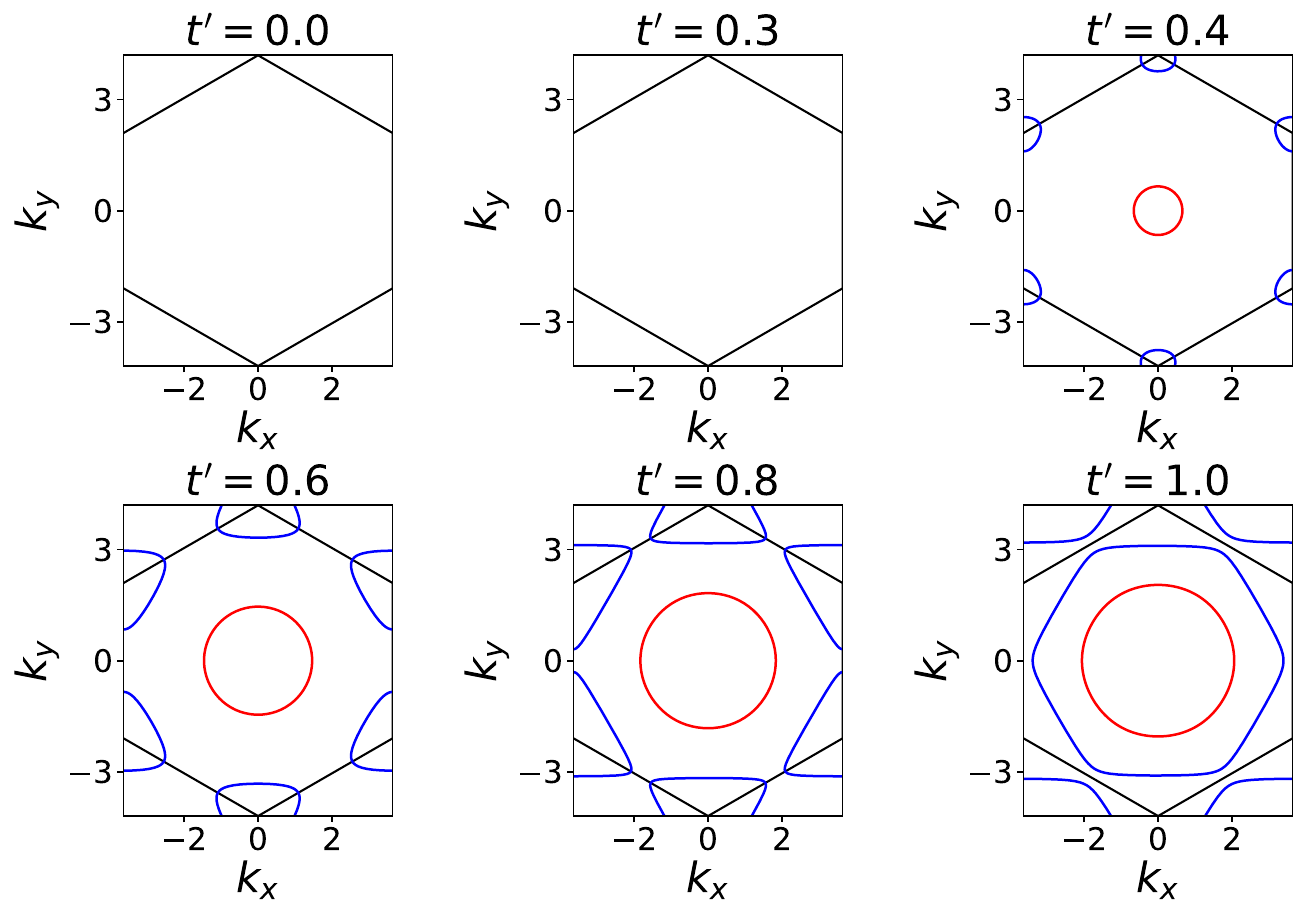}
\caption{\raggedright Evolution of the noninteracting Fermi surface of the honeycomb lattice at half filling for different values of $t'$. The black hexagons mark the first Brillouin zone boundary. Red and blue contours denote the electron pocket around $\Gamma$ and the hole pockets around $K$ and $K'$, respectively.}\label{fig:fs_hc}
\end{figure}

Figure~\ref{fig:band_hc_tp} shows the noninteracting bands for $t'/t=0$, $0.3$, $0.33$, and $0.4$, and Fig.~\ref{fig:fs_hc} the corresponding Fermi surfaces. For $t'/t<1/3$, the Fermi surface reduces to the Dirac points. Beyond $t'/t=1/3$, the upper band drops below the Fermi level around $\Gamma$, forming an electron pocket, and hole pockets open around $K$ and $K'$ (Sec.~\ref{R}A).

\newpage
\newpage

\bibliographystyle{apsrev4-2}
\bibliography{biblio}
\end{document}